\pdfoutput=1
\documentclass[aps,prl,reprint,superscriptaddress,floatfix]{revtex4-2}
\usepackage{amsmath,amssymb}
\usepackage{graphicx}
\usepackage{booktabs,multirow,placeins}
\usepackage[percent]{overpic}
\usepackage{xcolor}
\usepackage[hidelinks]{hyperref}
\graphicspath{{fig/}}
\hypersetup{
  pdftitle={Coupled Tensor Networks for Dynamical Phase Transitions},
  pdfauthor={Yixin Zhao, Zixuan Lu, Fei Yan, Ying Tang, and Pan Zhang}
}

\begin{document}

\title{Coupled Tensor Networks for Dynamical Phase Transitions}

\author{Yixin Zhao}
\thanks{These authors contributed equally to this work.}
\affiliation{Beijing Key Laboratory of Fault-Tolerant Quantum Computing, Beijing Academy of Quantum Information Sciences, Beijing 100193, China}
\affiliation{Beijing National Laboratory for Condensed Matter Physics, Institute of Physics, Chinese Academy of Sciences, Beijing 100190, China}
\affiliation{University of Chinese Academy of Sciences, Beijing 100049, China}

\author{Zixuan Lu}
\thanks{These authors contributed equally to this work.}
\affiliation{School of Fundamental Physics and Mathematical Sciences, Hangzhou Institute for Advanced Study, UCAS, Hangzhou 310024, China}
\affiliation{CAS Key Laboratory for Theoretical Physics, Institute of Theoretical Physics, Chinese Academy of Sciences, Beijing 100190, China}
\affiliation{University of Chinese Academy of Sciences, Beijing 100049, China}

\author{Fei Yan}
\affiliation{Beijing Key Laboratory of Fault-Tolerant Quantum Computing, Beijing Academy of Quantum Information Sciences, Beijing 100193, China}

\author{Ying Tang}
\email{jamestang23@gmail.com}
\affiliation{Institute of Fundamental and Frontier Sciences, University of Electronic Science and Technology of China, Chengdu 611731, China}
\affiliation{School of Physics, University of Electronic Science and Technology of China, Chengdu 611731, China}

\author{Pan Zhang}
\email{panzhang@itp.ac.cn}
\affiliation{CAS Key Laboratory for Theoretical Physics, Institute of Theoretical Physics, Chinese Academy of Sciences, Beijing 100190, China}
\affiliation{School of Fundamental Physics and Mathematical Sciences, Hangzhou Institute for Advanced Study, UCAS, Hangzhou 310024, China}

\begin{abstract}
In stochastic many-body dynamics, ensembles of rare trajectories undergo dynamical phase transitions, from active--inactive coexistence in glass formers to criticality in particle transport. Their long-time statistics are encoded in the leading eigenstates of tilted generators, yet interphase barriers and closing gaps trap single-state solvers. These eigenstates lie in a low-dimensional subspace of competing phases. We construct this subspace with coupled tensor networks and obtain the eigenstates by projecting the generator onto it. Realized with matrix product states, this approach reaches 3D volumes tenfold beyond prior work, resolves narrow coexistence in kinetically constrained models, tracks 2D spectral gap closure in exclusion processes, and extends to non-Hermitian currents. More broadly, it offers a principled route to metastability and phase competition across many-body physics.
\end{abstract}

\maketitle
\addtocontents{toc}{\protect\setcounter{tocdepth}{-1}}

\textit{Introduction.}---Many-body systems with featureless static states can nonetheless undergo genuine phase transitions in space-time trajectories, governing glassy arrest, intermittent switching, and anomalous transport \cite{Merolle2005,Hedges2009,AppertRolland2008,LecomteRing2012,GarrahanLesanovsky2010}. Much as equilibrium statistical mechanics probes order through conjugate fields, large-deviation theory exposes these dynamical phases by biasing time-integrated observables \cite{Lecomte2005,Lecomte2007,Touchette2009,JackSollich2010}. For a continuous-time Markov process with $K_T$ configuration changes over time $T$, a biasing field $s$ defines the trajectory partition function $Z_T(s)=\langle e^{-sK_T}\rangle \asymp e^{T\theta(s)}$, whose scaled cumulant generating function (SCGF) $\theta(s)$ is the leading eigenvalue of the tilted generator $W_s$, while its leading eigenvectors determine configuration statistics in the time bulk of biased trajectories \cite{Chetrite2015,JackInteractions2015,GarrahanGauge2016,Causer2021}. Such tilted generators capture diverse dynamical transitions, including first-order transitions in kinetically constrained models \cite{FredricksonAndersen1984,RitortSollich2003,GarrahanChandler2003,ChandlerGarrahan2010,Garrahan2007,GarrahanHistories2009,Elmatad2010,Bodineau2012,BLT2012}, continuous transitions in diffusive exclusion processes \cite{AppertRolland2008,LecomteRing2012}, and non-Hermitian current transitions in driven transport \cite{HelmsChan2020}.

Numerical approaches to dynamical large deviations, from population-dynamics (cloning) algorithms \cite{Giardina2006,Giardina2011,Nemoto2016,GuevaraHidalgo2017,Nemoto2017} to variational tensor network and neural network states \cite{Schollwock2011,VerstraeteCirac2006,Orus2014,Carleo2017,WuVAN2019,HibatAllah2020}, have pushed calculations far beyond exact diagonalization (ED) \cite{Banuls2019,HelmsChan2020,Causer2020XOR,Causer2021,Casert2021,Causer2022,Causer2023,Tang2024,Liu2026}. However, single-state solvers struggle across dynamical transitions. Near first-order coexistence, finite-size behavior forms an avoided crossing of the two leading eigenvalues whose gap closes exponentially with system volume \cite{Nemoto2017,Banuls2019,Jack2020FA}. Interphase barriers then trap sampling and local updates in a single phase, while the vanishing gap renders the SCGF insensitive to phase weights, masking severe errors in the bimodal eigenstate that distort observables and biased-trajectory dynamics. Even expressive single-state ans\"atze, such as deep neural networks and two-dimensional tensor networks, therefore fail at coexistence. At continuous transitions, algebraically closing gaps similarly degrade convergence \cite{Causer2023,Liu2026}.

In this Letter, we show that the leading eigenstates across these transitions are governed by only a few competing macroscopic phases. Decoupling within-phase structure from interphase competition reduces the problem to an $m$-dimensional subspace, with $m$ chosen adaptively \cite{SM}, resolved directly via the projected generator. We realize this with coupled tensor networks, specifically matrix product states (cpMPS) at $m=2$, using a shared block-MPS basis \cite{Schollwock2011,Dolgov2014} to evaluate their effective couplings deterministically. In the Fredrickson--Andersen (FA) model up to three dimensions, cpMPS tracks hysteresis-free transitions reaching $40^2$ and $12^3$ sites and resolves bimodal distributions inside narrow coexistence windows (e.g., $\Delta s\sim 10^{-9}$ at $N=64$) where single-state tensor and neural networks collapse onto one phase. In the open symmetric simple exclusion process (SSEP) \cite{Causer2023}, it tracks the closing 2D spectral gap and its scaling, and through biorthogonal subspaces extends to non-Hermitian current transitions in the 2D and 3D driven asymmetric simple exclusion process (ASEP) \cite{HelmsChan2020}.

\begin{figure}[t]
 \centering
 \includegraphics[width=\columnwidth]{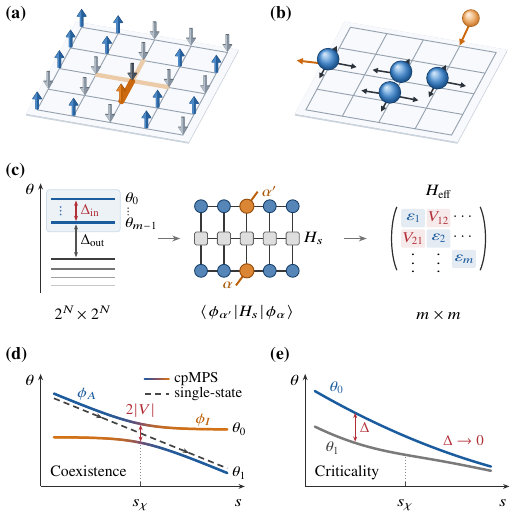}
 \caption{Lattice models and coupled matrix product states (cpMPS).
 (a) Facilitated flips in 2D FA; an occupied neighbor (orange) enables adjacent flips.
 (b) Bulk hopping (symmetric in SSEP, biased in ASEP) and reservoir exchange on open lattices.
 (c) Near a transition, the $m$ leading eigenvalues of the $2^N\times 2^N$ generator form an isolated cluster ($\Delta_{\rm in}\ll\Delta_{\rm out}$). cpMPS represents the $m$ competing phases in a shared block MPS, whose center tensor carries the branch index $\alpha$, and contracts it exactly with the matrix product operator (MPO) of $H_s$ to form the $m\times m$ effective generator $H_{\rm eff}$.
 (d) At first-order coexistence, the active ($\phi_A$, blue) and inactive ($\phi_I$, orange) phases form an avoided crossing with minimum gap $2|V|$ at $s_\chi$; cpMPS follows both eigenvalues, whereas a single-state solver (dashed) stays on one branch.
 (e) At criticality, cpMPS resolves the spectral gap $\Delta=\theta_0-\theta_1$, which closes beyond $s_\chi$ and sets the relaxation time $\tau_s=1/\Delta$.}
 \label{fig:cpmps}
\end{figure}

\textit{Models and dynamical large deviations.}---We consider binary occupations $n_i\in\{0,1\}$ on $d$-dimensional open hypercubic lattices of $N=L^d$ sites. In the FA model, illustrated in Fig.~\ref{fig:cpmps}(a), an empty site $i$ flips to $1$ at rate $c f_i$ and an occupied site empties at rate $(1-c)f_i$, where $f_i$ counts occupied nearest neighbors \cite{Casert2021,Causer2023}. Pinning the origin corner spin to $1$ leaves $N-1$ mobile sites with a Bernoulli equilibrium measure $\pi$ of density $c$.

In the open exclusion processes, illustrated in Fig.~\ref{fig:cpmps}(b), particles hop to vacant nearest neighbors while boundary reservoirs inject and remove particles at rate $1/2$ per channel, with one channel per boundary site in 2D SSEP \cite{Causer2023} and one per outward boundary bond otherwise \cite{HelmsChan2020}. Symmetric hopping at unit rate defines the reversible SSEP, whose equilibrium $\pi$ is uniform at density $1/2$. Asymmetric hopping at rate $p$ along each positive axis and $q$ in reverse defines the driven ASEP, studied at $(p,q)=(0.9,0.1)$ in 2D \cite{HelmsChan2020} and $(0.99,0.01)$ in 3D.

In FA and the SSEP, the activity $K_T$ counts all configuration jumps, and a positive field $s$ multiplies each off-diagonal rate $w_{x\to y}$ by $e^{-s}$ while keeping the escape rates $r_x=\sum_{y\ne x}w_{x\to y}$ fixed. Detailed balance with respect to $\pi$ maps $W_s$ via $H_s=\Pi^{-1/2}W_s\Pi^{1/2}$, with $\Pi_{xx}=\pi(x)$, to the real symmetric operator ($x\ne y$)
\begin{equation}
 (H_s)_{yx}=e^{-s}\sqrt{w_{x\to y}w_{y\to x}},\qquad
 (H_s)_{xx}=-r_x .
 \label{eq:activity-tilt}
\end{equation}
Its leading eigenvalue $\theta(s)$ gives the mean activity $k(s)=-\theta'(s)$ and susceptibility $\chi(s)=\theta''(s)$ peaking at $s_\chi$ \cite{Nemoto2017}. From the normalized leading eigenvector $\psi_s$, the time-bulk occupation distribution is $P_s(n)=\sum_{x:\,n(x)=n}|\psi_s(x)|^2$, where $n(x)$ counts occupied mobile sites in FA and total particles in the SSEP. In the driven ASEP, biasing the integrated current $\mathbf{J}_T$ via $\langle e^{\boldsymbol\lambda\cdot\mathbf{J}_T}\rangle\asymp e^{T\theta(\boldsymbol\lambda)}$ yields a non-Hermitian generator $W_{\boldsymbol\lambda}^{\rm ASEP}$ \cite{HelmsChan2020}, detailed in the Supplemental Material (SM) \cite{SM}. Without detailed balance, its left and right eigenvectors differ and require biorthogonal treatment. At fixed transverse bias $\lambda_y=-0.5$ in 2D and $\lambda_y=\lambda_z=-1$ in 3D, scanning $\lambda_x$ gives the longitudinal current $J_x=\partial_{\lambda_x}\theta$ and susceptibility $\chi_x=\partial_{\lambda_x}^2\theta$.

\begin{figure*}[t]
 \centering
 \includegraphics[width=\textwidth]{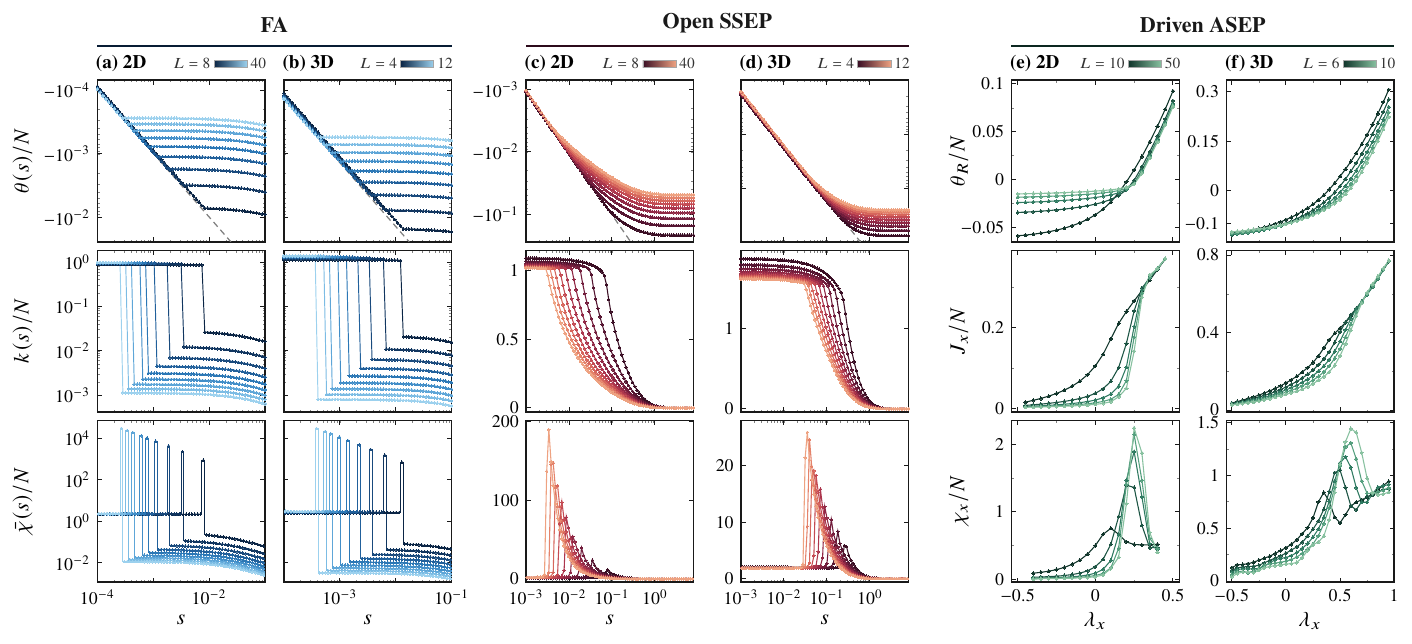}
 \caption{Dynamical fluctuations in 2D/3D FA ($c=0.5$), open SSEP, and driven ASEP ($D\le 96$). For FA [(a),(b)] and the open SSEP [(c),(d)], rows show $\theta(s)/N$, mean activity $k(s)/N$, and interval-averaged susceptibility $\bar\chi(s)/N=-\Delta k/(N\Delta s)$; dashed lines show the linear $s=0$ expansion at largest $L$. For the driven ASEP [(e) 2D, $\lambda_y=-0.5$; (f) 3D, $\lambda_y=\lambda_z=-1$], rows show $\theta_R/N$, longitudinal current $J_x/N$, and susceptibility $\chi_x/N$ versus $\lambda_x$. Color gradients indicate $L$ ($N=L^d$).}
 \label{fig:activity-statistics}
\end{figure*}

\textit{Coupled matrix product states.}---At a dynamical transition, the $m$ leading modes of the competing phases split by a tiny gap $\Delta_{\rm in}$, whereas excitations within each phase lie across a much larger gap $\Delta_{\rm out}\gg\Delta_{\rm in}$, as illustrated in Fig.~\ref{fig:cpmps}(c). Single-state optimization conflates representing each phase with resolving their tiny splittings and weights. We decouple the two tasks by absorbing the internal correlations of each phase into an MPS component $\phi_\alpha(s)$ and writing
\begin{equation}
 \psi_s^{\mathrm{cpMPS}}
 =\sum_{\alpha=1}^{m}c_\alpha(s)\phi_\alpha(s),
 \qquad \mathbf{c}^\dagger S \mathbf{c}=1 ,
 \label{eq:cpmps-ansatz}
\end{equation}
where $S_{\alpha\beta}=\phi_\alpha^\dagger\phi_\beta$ is the overlap matrix and $\mathbf{c}=(c_1,\ldots,c_m)^T$ collects the mixing amplitudes. Contracting $H_s$ in this basis reduces the $2^N\times 2^N$ operator to the $m\times m$ projected generator $(H_{\mathrm{eff}})_{\alpha\beta}=\phi_\alpha^\dagger H_s\phi_\beta$, and solving $H_{\mathrm{eff}}\mathbf{c}_j=\theta_j S \mathbf{c}_j$ yields the SCGF $\theta_0$, the leading state $\psi_0$, and orthogonal subleading states $\psi_{j>0}$. For non-Hermitian generators such as $W_{\boldsymbol\lambda}^{\rm ASEP}$, independent left and right MPS bases $\Phi_L$ and $\Phi_R$ generalize this projection to the biorthogonal eigenproblem $(\Phi_L^\dagger W_{\boldsymbol\lambda}^{\rm ASEP}\Phi_R)\mathbf{c}_R=\theta_R(\Phi_L^\dagger\Phi_R)\mathbf{c}_R$ for the leading eigenvalue $\theta_R$.

The subspace dimension $m$ is chosen adaptively by enlarging it until the leading spectral separation, residuals, and observables stabilize \cite{SM}. For all transitions studied here, two competing branches ($m=2$) suffice: active and inactive phases in FA, particle-poor and particle-rich branches in the SSEP, and low- and high-current regimes in the ASEP. Mapping the lattice lexicographically onto a 1D chain represents the generator as an exact matrix product operator (MPO), while both branches share a block MPS carrying the branch index $\alpha\in\{1,2\}$ on the center tensor, as shown in Fig.~\ref{fig:cpmps}(c) \cite{Schollwock2011,Dolgov2014}. Each two-site sweep update targets the two highest local eigenvectors and truncates to bond dimension $D$ via an equal-weight singular-value decomposition, protecting the weaker branch under compression. Away from the transition, where the metastable branch drops below excitations within the dominant phase, we warm-start each field step by augmenting the propagated pair with a simple physical seed (e.g., a low-occupation state near the pinned corner in FA) and retaining the two leading projected eigenstates \cite{SM}. Accuracy is certified by exact full-space MPO residuals $r_j=\|(H_s-\theta_j)\psi_j\|$ or by wave-function fidelity against exact or high-$D$ references where available.

Once converged, the subspace directly yields the leading spectral gap $\Delta=\theta_0-\theta_1$. More generally, diagonalizing a physical order parameter or phase projector within the converged eigenbasis rotates it into pure-phase states and exposes their effective couplings \cite{SM}. In FA ($m=2$), diagonalizing the low-occupation projector $Q=\mathbf{1}_{n\le 4}$ in $\{\psi_0,\psi_1\}$ separates the active and inactive phases $\phi_A,\phi_I$, with eigenvalues $Q_A<Q_I$. In this phase basis, coexistence reduces to the two-level avoided crossing in Fig.~\ref{fig:cpmps}(d), governed by the detuning $\delta=(H_{\mathrm{eff}})_{II}-(H_{\mathrm{eff}})_{AA}$ and coupling $V=(H_{\mathrm{eff}})_{AI}$,
\begin{equation}
 \Delta_{\rm proj}=\sqrt{\delta^2+4|V|^2},\qquad
 |c_I|^2=\frac{1}{2}\left(1+\frac{\delta}{\Delta_{\rm proj}}\right),
 \label{eq:cpmps-mixing}
\end{equation}
giving $P_{\rm low}=Q_A(1-|c_I|^2)+Q_I|c_I|^2$, with equal weights and $\Delta_{\rm proj}=2|V|$ at $\delta=0$. Equation~(\ref{eq:cpmps-mixing}) explains why exact MPS contractions are decisive: each pure phase here has low entanglement and is compactly captured by an MPS, while exact MPS--MPO contractions avoid sampling noise and approximate environments, resolving $\delta$ finer than the exponentially small $|V|$.

\textit{Dynamical fluctuations in two and three dimensions.}---Across all three models in 2D and 3D, cpMPS tracks both sharp first-order and smooth continuous transitions without hysteresis, as shown in Fig.~\ref{fig:activity-statistics}. For FA and the open SSEP in Figs.~\ref{fig:activity-statistics}(a)--\ref{fig:activity-statistics}(d), cpMPS reaches $40\times 40$ squares and $12\times 12\times 12$ cubes, expanding 3D system volumes by more than an order of magnitude over prior neural network studies \cite{Tang2024,Liu2026}, while running substantially faster than projected entangled pair state (PEPS) and neural network solvers at matched fields (End Matter, Table~\ref{tab:timings}). In FA, $\theta(s)/N$ develops a sharp kink and $k(s)/N$ drops abruptly, whereas in the SSEP both vary smoothly with a growing susceptibility peak. Finite-size scaling across 1D--3D models (End Matter, Tables~\ref{tab:kcm-scaling} and~\ref{tab:ssep-scaling}; see also the SM \cite{SM}) confirms diffusive behavior in the SSEP, with $s_\chi\propto L^{-1.93}$ in 2D ($L=8$--$40$) and $L^{-1.85}$ in 3D, and volume scaling in FA, with $s_\chi\propto L^{-2.08}$ in 2D and $L^{-3.18}$ in 3D at $c=0.5$; the slight excess above $d$ \cite{Bodineau2012,BLT2012,Nemoto2017,Jack2020FA,Casert2021} arises from missing open-boundary bonds that reduce active-phase activity by a factor of $1-1/L$ \cite{SM}.

Coarse $s$ grids underestimate the sharp FA peak, yet the pure-phase states barely change across the narrow coexistence window. Fixing the converged two-phase basis and diagonalizing $H_{\mathrm{eff}}(s)$ on a fine grid therefore requires no further optimization, resolving smooth susceptibility peaks of order $10^9$ per site with widths below $10^{-9}$ on both $8^2$ and $4^3$ lattices \cite{SM}.

For the driven open ASEP in Figs.~\ref{fig:activity-statistics}(e) and~\ref{fig:activity-statistics}(f), biorthogonal cpMPS extends naturally to non-Hermitian current-biased dynamics, tracking the sharpening current crossover up to $50^2$ sites in 2D and $10^3$ sites in 3D \cite{SM}. Extrapolating the current susceptibility peak $\lambda_c(L)$ linearly in $1/L$ \cite{HelmsChan2020} gives $\lambda_c(\infty)\approx 0.309$ in 2D, consistent with Ref.~\cite{HelmsChan2020}, and an estimate $\lambda_c(\infty)\approx 0.927$ in 3D over $L=7$--$10$ \cite{SM}.

\begin{figure}[!t]
  \centering
  \includegraphics[width=\columnwidth]{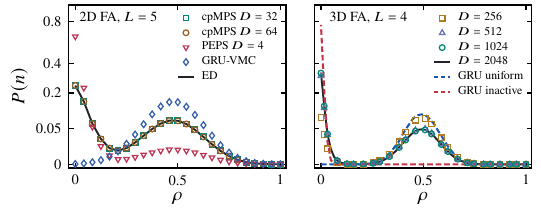}
  \caption{Occupation distributions $P(n)$ at FA coexistence ($c=0.5$) versus mobile density $\rho=n/(N-1)$ (square-root scale). Left: $5\times 5$ square at the midpoint $s^*\approx 0.0247$ (low-occupation weight $P_{\rm low}=50\%$), comparing cpMPS, simple-update PEPS ($D=4$), and gated recurrent unit variational Monte Carlo (GRU-VMC) \cite{HibatAllah2020,Casert2021,Tang2024} against ED. Right: $4\times 4\times 4$ cube at $s^*\approx 0.0136$, comparing cpMPS across bond dimensions $D$ with GRU-VMC initialized in the uniform or inactive state. Peaks mark inactive ($\rho\approx 0$) and active ($\rho\approx c$) phases.}
  \label{fig:fa-window}
\end{figure}

\textit{Resolving coexistence in the FA model.}---At first-order coexistence, the occupation distribution $P_s(n)$ is strictly bimodal in Fig.~\ref{fig:fa-window}, reflecting intermittent switching between the inactive and active phases in long biased trajectories \cite{Jack2020FA}; missing either peak misrepresents coexistence as a single homogeneous phase. We quantify wave-function accuracy by the infidelity $1-F = 1 - |\psi_{\rm ref}^\dagger\psi|^2$ against ED or high-$D$ cpMPS. On the $5\times 5$ square at the exact midpoint $s^*$ ($P_{\rm low}=50\%$), single-state solvers fail with $1-F\simeq 0.5$: simple-update PEPS at $D=4$ is heavily skewed toward the inactive phase, whereas Rayleigh-optimized PEPS \cite{SM} and GRU-VMC stay trapped in the active phase despite per-site SCGF errors of only $\sim 5\times 10^{-5}$; intersecting separate forward and backward single-state scans locates $s_\chi$ coarsely but cannot resolve mixing weights or $|V|$. By contrast, cpMPS matches ED across the entire distribution, reaching $P_{\rm low}=50.00\%$ and $1-F=1.9\times 10^{-8}$ at $D=64$ at a fraction of the computational cost (Table~\ref{tab:timings}). On the $4\times 4\times 4$ cube, where ED and PEPS are impractical, GRU-VMC stays completely locked in its initial branch, whereas cpMPS converges systematically to the bimodal distribution as $D$ increases \cite{SM}.

Compressing the active and inactive components separately reveals why larger $D$ is needed at coexistence even though each phase is simple. On the $8\times 8$ square, representing the bimodal state to $1-F\le 10^{-3}$ with fixed reference weights takes only $D=4$ per phase, whereas determining the weights from $H_{\rm eff}$ requires $D=160$. As expected from Eq.~(\ref{eq:cpmps-mixing}), truncation at smaller $D$ causes an error in $\delta$ larger than the exponentially small coupling $|V|$, distorting the mixing weights even when the SCGF has already converged. A controlled comparison on $8\times 8$ in the SM \cite{SM} further confirms that single-state MPS under the identical 1D mapping remains trapped on the active branch up to $D=256$, whereas coupled two-state optimization resolves the full crossover.

The converged subspaces also quantify the coexistence width and projected gap. Comparing $8^2$ and $4^3$ lattices at $N=64$, both $2|V|$ and $|\partial_s\delta|$ increase in 3D and largely cancel in the ratio $2|V|/|\partial_s\delta|$ from Eq.~(\ref{eq:cpmps-mixing}), giving nearly identical coexistence widths of $\sim 10^{-9}$. As $N$ increases in both 2D and 3D, $\Delta_{\rm proj}$ decays exponentially as $\Delta_{\rm proj}\propto e^{-aN}$, where the decay rate $a$ matches the ideal active--inactive overlap slope $-\frac{1}{2}\ln(1-c)$. By contrast, $\Delta_{\rm proj}$ decays much more slowly in 1D chains at the same $N$, highlighting why coexistence is markedly harder to resolve in 2D and 3D than in 1D \cite{SM}. As $|V|$ shrinks exponentially toward machine precision, direct weight selection from $H_{\rm eff}$ is limited to mesoscopic sizes, whereas moderate $D$ still eliminates hysteresis and tracks transitions and $\Delta_{\rm proj}$ up to $N\sim 10^3$.

\begin{figure}[!t]
 \centering
 \includegraphics[scale=1.0]{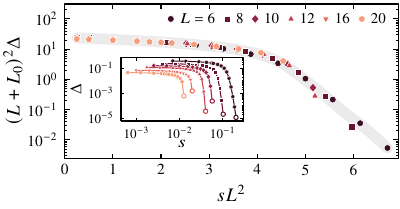}
 \caption{Finite-size scaling of the spectral gap $\Delta=\theta_0-\theta_1$ in the 2D open SSEP ($L=6$--$20$). The main panel shows $(L+L_0)^2\Delta$ versus $sL^2$ with $L_0=2.33$ for points resolved above the MPO residuals, $\Delta>\max(r_0,r_1)$; the gray band guides the eye. The inset shows unscaled $\Delta$ versus $s$, with open circles marking the first excluded point for each size.}
 \label{fig:ssep-gap}
\end{figure}

\textit{SSEP spectral gap and finite-size scaling.}---Whereas FA probes asymmetric weight selection across an exponentially narrow first-order window, equal reservoir rates in the open SSEP enforce global particle--hole symmetry across a continuous transition. Because symmetry fixes the leading state to equal-weight particle-poor and particle-rich branches \cite{SM}, the key test is how accurately a solver captures the competing pair and their spectral separation. Benchmarks near the crossover in the SM \cite{SM} confirm that cpMPS substantially lowers the leading eigenstate residual over single-state solvers in both 2D and 3D.

The projected generator also reveals how relaxation slows as the density distribution splits into two peaks, with $\Delta(s,L)=\theta_0-\theta_1$ setting the longest relaxation time $\tau_s=1/\Delta$ in the tilted ensemble, as illustrated in Fig.~\ref{fig:cpmps}(e). On the $8\times8$ square, increasing $x=sL^2$ from $0.25$ to $5.41$ slows relaxation by a factor of $90$ ($\tau_s$ rises from $4.37$ to $392$).

This slowing down connects continuously to the diffusive mode at zero bias in Fig.~\ref{fig:ssep-gap}. The large-$L$ behavior $\Delta(0,L)\sim 2\pi^2/L^2$ \cite{Salez2022} and the susceptibility peak shift $s_\chi\propto L^{-1.99}$ over $L=6$--$20$ \cite{Bertini2002,AppertRolland2008,LecomteRing2012} suggest the scaling form $\Delta(s,L)\sim L^{-2}\mathcal{G}(sL^2)$ \cite{FisherBarber1972}. At five fixed values of $x$ from $0.25$ to $2$, local exponents drift toward 2 with increasing size, as shown in the SM \cite{SM}. Rescaling the gap by $(L+L_0)^2$ brings the $L=6$--$20$ data onto a common curve, revealing a gradual decrease of the scaled gap at weak bias followed by a sharp drop across the crossover.

\textit{Discussion.}---Our results show that the breakdown of single-state solvers near dynamical phase transitions is structural, not merely a matter of ansatz capacity: the leading spectral sector is governed by a low-dimensional subspace of competing phases whose splittings and weights are difficult to separate by optimizing a single state. Realized at $m=2$ with cpMPS, subspace projection unifies three distinct dynamical regimes up to three dimensions, revealing the internal avoided-crossing structure of narrow FA coexistence, the closing spectral gap and relaxation timescale of the tilted SSEP, and non-Hermitian current transitions in the driven ASEP.

Access to the true leading eigenstate enables rare-trajectory sampling at coexistence and criticality \cite{Bortz1975,Bolhuis2002,Chetrite2015,GarrahanGauge2016,Klymko2018,Garrahan2018,Carollo2018Doob,Rose2021}. Whereas single-phase guiding functions \cite{Ray2018,Causer2021,Oakes2020,Zhao2025Doob} miss competing branches, a cpMPS guiding function spans the competing-phase subspace to resolve interphase switching and critical trajectory fluctuations. Retaining competing branches during finite-time evolution \cite{Vidal2004TEBD,Haegeman2016TDVP,Causer2022,Tang2024,Liu2026} likewise provides a route to study nucleation and relaxation times in higher dimensions.

More broadly, competing macroscopic phases in many-body systems often manifest as a small cluster of nearly degenerate extremal modes. This structure governs equilibrium transfer matrices, as verified in the SM on the 2D Ising model \cite{Onsager1944,SM}, absorbing-state transitions in reaction--diffusion systems \cite{Hinrichsen2000}, and dissipative transitions in open quantum dynamics \cite{GarrahanLesanovsky2010,Minganti2018,Carollo2019LDP,Causer2025QEast}, where resolving the slowest modes also bears directly on classical and quantum Mpemba effects \cite{LuRaz2017Mpemba,Carollo2021Mpemba}. As a broader quantum analog, competing ground-state orders in correlated systems such as the 2D Fermi--Hubbard model \cite{Zheng2017Hubbard,Xu2024Hubbard} pose a related subspace problem. Tackling such strongly entangled phases calls for more expressive ans\"atze, yet our decoupling of within-phase structure from interphase projection remains independent of the underlying form. It can therefore be paired with higher-dimensional tensor networks, neural quantum states, or quantum circuits \cite{McClean2017QSE,Colless2018}.

\begin{acknowledgments}
F.Y. acknowledges support from the National Natural Science Foundation of China (Grants No.~92476206 and No.~12322413) and the Beijing Natural Science Foundation (Grant No.~JQ25014). Y.T. acknowledges support from the National Natural Science Foundation of China (Grants No.~12322501 and No.~12575035). P.Z. acknowledges support from the National Natural Science Foundation of China (Grants No.~12325501, No.~12047503, and No.~12247104). An implementation of our method is publicly available \cite{cpMPSCode}.
\end{acknowledgments}

\textit{AI disclosure.}---Large language models (Gemini~4 and GPT-6.3) were used to assist with code development, figure preparation, and language editing; the authors verified all derivations, numerical results, and text and take full responsibility for the manuscript.

\bibliography{ref}

\clearpage
\onecolumngrid
\begin{center}
\textbf{\large End Matter}
\end{center}
\vspace{0.3em}
\twocolumngrid
\newcommand{\emTableStyle}{\footnotesize\setlength{\tabcolsep}{0pt}\renewcommand{\arraystretch}{1.15}}

\begin{table}[!t]
\centering
\caption{Single-field GPU wall times and coexistence-midpoint accuracy for the FA model ($c=0.5$), showing low-occupation weight $P_{\rm low}$, infidelity $1-F$, and per-site SCGF error $|\Delta\theta|/N=|\theta-\theta_{\rm ref}|/N$. PEPS ($D=4$) uses simple update (SU) or Rayleigh optimization (Ray.), evaluated in the full $2^{24}$-state space on $5\times 5$ (with full-space contraction during Rayleigh optimization) and with boundary bond $\chi_{\rm env}=100$ on $8\times 8$; GRU-VMC ($1\times 128$) stops at $480\,\mathrm{s}$ ($8^2$ sampling errors: $8\times 10^{-4}$ in $1-F$, $1.7\times 10^{-6}$ in $|\Delta\theta|/N$).}\label{tab:timings}
\emTableStyle
\begin{tabular*}{\columnwidth}{@{\extracolsep{\fill}}lrrcc@{}}
\toprule
Method & Time (s) & $P_{\rm low}$ (\%) & $1-F$ & $|\Delta\theta|/N$\\
\midrule
\multicolumn{5}{@{}l}{\textit{(a) 2D FA, $5\times 5$ (ED reference)}}\\
\hspace{0.4em}cpMPS, $D=24$ & 7.6 & 49.91 & $4.7\times10^{-6}$ & $6.8\times10^{-7}$\\
\hspace{0.4em}cpMPS, $D=64$ & 6.9 & 50.00 & $1.9\times10^{-8}$ & $4.9\times10^{-9}$\\
\hspace{0.4em}PEPS (Ray.) & 52.4 & 0.34 & $4.9\times10^{-1}$ & $5.3\times10^{-5}$\\
\hspace{0.4em}PEPS (SU) & 62.0 & 94.37 & $5.2\times10^{-1}$ & $1.5\times10^{-2}$\\
\hspace{0.4em}GRU-VMC & 480.3 & 0.32 & $4.9\times10^{-1}$ & $5.5\times10^{-5}$\\
\hspace{0.4em}ED & 16.5 & 50.00 & 0 & 0\\
\addlinespace[4pt]
\multicolumn{5}{@{}l}{\textit{(b) 2D FA, $8\times 8$ ($D=2048$ cpMPS reference)}}\\
\hspace{0.4em}cpMPS, $D=128$ & 38.3 & 38.89 & $1.4\times10^{-2}$ & $1.9\times10^{-10}$\\
\hspace{0.4em}cpMPS, $D=256$ & 93.2 & 50.03 & $1.2\times10^{-5}$ & $8.1\times10^{-12}$\\
\hspace{0.4em}PEPS (Ray.) & 484.9 & ${<}0.01$ & $5.1\times10^{-1}$ & $2.2\times10^{-6}$\\
\hspace{0.4em}PEPS (SU) & 218.6 & 96.91 & $9.5\times10^{-1}$ & $3.5\times10^{-2}$\\
\hspace{0.4em}GRU-VMC & 480.0 & ${<}0.01$ & $5.1\times10^{-1}$ & $5.4\times10^{-6}$\\
\hspace{0.4em}cpMPS, $D=2048$ & --- & 50.37 & 0 & 0\\
\addlinespace[4pt]
\multicolumn{5}{@{}l}{\textit{(c) 3D FA, $3\times 3\times 3$ (ED reference)}}\\
\hspace{0.4em}cpMPS, $D=64$ & 7.3 & 49.98 & $1.9\times10^{-6}$ & $4.3\times10^{-7}$\\
\hspace{0.4em}GRU-VMC & 480.3 & 0.14 & $5.0\times10^{-1}$ & $1.0\times10^{-4}$\\
\hspace{0.4em}ED & 47.3 & 50.00 & 0 & 0\\
\bottomrule
\end{tabular*}
\end{table}

\textit{Computational cost and coexistence accuracy.}---At first-order coexistence, converging the SCGF is insufficient; a solver must resolve the bimodal eigenstate itself at practical cost. Table~\ref{tab:timings} compares single-field runtimes on one NVIDIA Tesla V100S GPU alongside wave-function infidelity $1-F$ at the FA coexistence midpoint. On the $5\times 5$ and $3\times 3\times 3$ lattices, cpMPS reaches $1-F<5\times 10^{-6}$ in $7$--$8\,\mathrm{s}$—faster than ED, $7$--$9\times$ faster than PEPS, and over $60\times$ faster than GRU-VMC, with runtimes varying by less than $2\,\mathrm{s}$ across the $10\%$--$90\%$ coexistence window. On $5\times 5$, $D=64$ finishes slightly faster than $D=24$ because it converges in fewer sweeps. Single-state PEPS and GRU-VMC reach per-site SCGF errors of $10^{-5}$--$10^{-4}$ yet collapse onto one phase with $1-F\simeq 0.5$. On the $8\times 8$ square, where ED is infeasible and the gap closes to $2|V|\approx 2.3\times 10^{-8}$, increasing $D$ from $128$ to $256$ converges the mixing weights and lowers $1-F$ to $1.2\times 10^{-5}$ in $93\,\mathrm{s}$, whereas single-state solvers remain trapped in one phase.

\newpage
\begin{table}[!h]
\centering
\caption{System sizes $L$ and scaling exponents $\alpha_{\rm eff}$ ($s_\chi\propto N^{-\alpha_{\rm eff}}$) for 1D--3D FA and East models at $c=0.3$ and $0.5$. Values of $s_\chi$ use the $\bar\chi$ peak, refined to $P_{\rm low}=50\%$ for 1D/2D FA and 1D East at $c=0.5$ (GRU: GRU-VMC; Ref.~\cite{Casert2021} excludes the empty state without corner pinning).}\label{tab:kcm-scaling}
\emTableStyle
\begin{tabular*}{\columnwidth}{@{\extracolsep{\fill}}llcccccc@{}}
\toprule
& \multicolumn{4}{c}{Previous studies} & \multicolumn{3}{c}{cpMPS}\\
\cmidrule(lr){2-5}\cmidrule(l){6-8}
$d$ & Method & $L$ & $c{=}0.3$ & $c{=}0.5$ & $L$ & $c{=}0.3$ & $c{=}0.5$\\
\midrule
\multicolumn{8}{@{}l}{\textit{(a) FA model}}\\
\hspace{0.3em}1D & MPS\,\cite{Banuls2019} & 20--400 & ${\sim}1.22$ & ${\sim}1.14$ & 40--1024 & 1.17 & 1.11\\
\addlinespace[2pt]
\multirow{2}{*}{\hspace{0.3em}2D} & GRU\,\cite{Casert2021} & 8--32 & ${\sim}1.04$ & ${\sim}1.03$ & \multirow{2}{*}{8--40} & \multirow{2}{*}{1.04} & \multirow{2}{*}{1.04}\\
 & VAN\,\cite{Tang2024} & 4--6 & --- & 1.13 & & & \\
\addlinespace[2pt]
\hspace{0.3em}3D & --- & --- & --- & --- & 4--12 & 1.07 & 1.06\\
\addlinespace[4pt]
\multicolumn{8}{@{}l}{\textit{(b) East model}}\\
\multirow{2}{*}{\hspace{0.3em}1D} & MPS\,\cite{Banuls2019} & 20--400 & ${\sim}1.20$ & ${\sim}1.14$ & \multirow{2}{*}{40--1024} & \multirow{2}{*}{1.16} & \multirow{2}{*}{1.10}\\
 & MPS\,\cite{Causer2022} & 10--200 & --- & 1.24 & & & \\
\addlinespace[2pt]
\multirow{2}{*}{\hspace{0.3em}2D} & PEPS\,\cite{Causer2023} & 10--40 & 1.08 & 1.04 & \multirow{2}{*}{8--40} & \multirow{2}{*}{1.08} & \multirow{2}{*}{1.04}\\
 & VAN\,\cite{Tang2024} & 4--6 & --- & 1.39 & & & \\
\addlinespace[2pt]
\hspace{0.3em}3D & VAN\,\cite{Tang2024} & 2--4 & --- & 1.10 & 4--12 & 1.10 & 1.10\\
\bottomrule
\end{tabular*}
\end{table}

\begin{table}[!h]
\centering
\caption{System sizes $L$ and scaling exponents $\alpha_{\rm eff}$ ($s_\chi\propto N^{-\alpha_{\rm eff}}$) for the 1D--3D open SSEP, compared with diffusive scaling $2/d$.}\label{tab:ssep-scaling}
\emTableStyle
\begin{tabular*}{\columnwidth}{@{\extracolsep{\fill}}llccccc@{}}
\toprule
& \multicolumn{3}{c}{Previous studies} & \multicolumn{2}{c}{cpMPS} & \\
\cmidrule(lr){2-4}\cmidrule(lr){5-6}
$d$ & Method & $L$ & $\alpha_{\rm eff}$ & $L$ & $\alpha_{\rm eff}$ & $2/d$\\
\midrule
1D & --- & --- & --- & 128--1024 & 2.04 & 2\\
\addlinespace[2pt]
\multirow{2}{*}{2D} & PEPS\,\cite{Causer2023} & 10--40 & 0.92 & \multirow{2}{*}{12--40} & \multirow{2}{*}{0.95} & \multirow{2}{*}{1}\\
 & VAN\,\cite{Liu2026} & 4--10 & ${\sim}1.02$ & & & \\
\addlinespace[2pt]
3D & VAN\,\cite{Liu2026} & 3--5 & ${\sim}0.61$ & 5--12 & 0.62 & $2/3$\\
\bottomrule
\end{tabular*}
\end{table}

\textit{System sizes and cross-model scaling.}---Beyond resolving coexistence on fixed lattices, Tables~\ref{tab:kcm-scaling} and~\ref{tab:ssep-scaling} benchmark the system sizes $L$ and finite-size scaling exponents $\alpha_{\rm eff}$ reached by cpMPS across 1D--3D models against prior tensor network and neural network studies. Together with FA and the open SSEP, we include the 1D--3D East model~\cite{Banuls2019,Causer2022,Causer2023,Tang2024}, using $D=18$ for 1D KCMs and $D=96$ otherwise. Across models, cpMPS reaches $L=1024$ in 1D, $40^2$ sites in 2D, and $12^3$ sites in 3D—expanding 3D system volumes by $14\times$ in the open SSEP~\cite{Liu2026} and $27\times$ in the East model~\cite{Tang2024}, while providing the first 3D scaling for FA. The fitted exponents cleanly distinguish the two transition classes across dimensions: first-order transitions in FA and East obey volume scaling, $\alpha_{\rm eff}\approx 1$, whereas continuous criticality in the open SSEP obeys diffusive scaling, $\alpha_{\rm eff}\approx 2/d$. Omitting the smallest lattice size shifts $\alpha_{\rm eff}$ by less than $0.03$ across all models; full scan curves and $c=0.1$ fits appear in the SM~\cite{SM}.

\clearpage
\onecolumngrid
\begin{center}
\textbf{\large Supplemental Material}
\end{center}
\vspace{0.5em}

\setcounter{secnumdepth}{2}
\setcounter{equation}{0}
\setcounter{figure}{0}
\setcounter{table}{0}
\setcounter{section}{0}
\setcounter{subsection}{0}
\renewcommand{\theequation}{S\arabic{equation}}
\renewcommand{\thefigure}{S\arabic{figure}}
\renewcommand{\thetable}{S\Roman{table}}
\renewcommand{\thesection}{S\arabic{section}}
\renewcommand{\thesubsection}{S\arabic{section}.\arabic{subsection}}
\renewcommand{\theHequation}{S\arabic{equation}}
\renewcommand{\theHfigure}{S\arabic{figure}}
\renewcommand{\theHtable}{S\Roman{table}}
\renewcommand{\theHsection}{S\arabic{section}}
\renewcommand{\theHsubsection}{S\arabic{section}.\arabic{subsection}}
\makeatletter
\renewcommand{\p@subsection}{}
\makeatother

\vspace{1.0em}
\newcommand{\suppTableStyle}{\small\setlength{\tabcolsep}{3pt}\renewcommand{\arraystretch}{1.13}}

\section{Models and tilted generators}\label{sec:S1}
This section defines the lattice geometries, boundary conditions, and tilted Markov generators for all models studied in the Letter and in the additional benchmarks below: the 1D--3D Fredrickson--Andersen (FA) and East models, the 1D--3D open symmetric simple exclusion process (SSEP), and the 2D--3D current-biased open asymmetric simple exclusion process (ASEP).

\textit{Activity-tilted Markov dynamics.}
On an open hypercubic lattice $\Lambda$ of $N=L^d$ sites, each site carries a binary occupation $n_i\in\{0,1\}$ represented in the local basis $u_0=(1,0)^T$ and $u_1=(0,1)^T$, with local operators $\hat n_i=(u_1u_1^T)_i$, $\hat v_i=1-\hat n_i$, $\sigma_i^+=(u_1u_0^T)_i$, and $\sigma_i^-=(\sigma_i^+)^\dagger$. Writing configuration probabilities as column vectors $p(t)=\sum_x p_x(t)e_x$ evolving under the master equation $\partial_t p=W_0 p$ with transition rates $w_{x\to y}$, biasing the dynamical activity $K_T$ (which increments by unity at every spin flip, bulk particle hop, or boundary injection/removal) yields the tilted generator
\begin{equation}
W_s=\sum_x\sum_{y\ne x}w_{x\to y}\left(e^{-s}e_y e_x^T-e_x e_x^T\right).
\label{eq:supp-ws}
\end{equation}
Its leading eigenvalue gives the scaled cumulant generating function (SCGF) $\theta(s)=\lim_{T\to\infty}T^{-1}\log[\mathbf{1}^{T}e^{TW_s}p(0)]$.

\textit{Kinetically constrained models (FA and East).}
Denote the set of mobile sites by $M$, as illustrated in Fig.~1(a) of the Letter. In both kinetically constrained models (KCMs), a mobile spin can flip only when facilitated by occupied neighbors, giving
\begin{equation}
W_s^{\rm KCM}=\sum_{i\in M}\hat f_i
\left[e^{-s}\big(c\sigma_i^++(1-c)\sigma_i^-\big)-c\hat v_i-(1-c)\hat n_i\right],
\end{equation}
with additive facilitation operators
\begin{equation}
\hat f_i^{\rm FA}=\sum_{j\in\Lambda:\,|j-i|_1=1}\hat n_j,\qquad
\hat f_i^{\rm East}=\sum_{\mu:\,i-\mathbf e_\mu\in\Lambda}\hat n_{i-\mathbf e_\mu},
\end{equation}
where $\mathbf e_\mu$ is the unit vector along positive lattice axis $\mu$ (yielding the south-east and south-east-front East models in 2D and 3D). Because the completely empty state $|0^N\rangle$ has zero escape rate and disconnects dynamically from the active ergodic component, standard boundary prescriptions are used to work within a single irreducible ergodic sector: on 2D squares and 3D cubes we pin the origin corner spin to $1$ ($N-1$ mobile sites), and in the 1D East chain we pin the leftmost site to $1$; for the 1D open FA chain we keep all $N$ sites mobile with empty exterior boundaries and work in the reflection-even nonempty sector by projecting out $|0^N\rangle$ (where $H_s|0^N\rangle=0$). In every case, the equilibrium distribution $\pi$ is the Bernoulli product measure of density $c$ conditioned on the pinned sites and allowed sector.

\textit{Open SSEP.}
In the reversible open SSEP, illustrated in Fig.~1(b) of the Letter, particles hop symmetrically at unit rate across each undirected interior bond $\langle ij\rangle$, while boundary reservoirs inject and remove particles at equal rate $1/2$ per channel:
\begin{align}
W_s^{\rm SSEP}={}&
\sum_{\langle ij\rangle}\left[
e^{-s}(\sigma_i^-\sigma_j^++\sigma_i^+\sigma_j^-)-\hat n_i\hat v_j-\hat v_i\hat n_j\right]\nonumber\\
&+\frac12\sum_{i\in\partial\Lambda}m_i
\left[e^{-s}(\sigma_i^++\sigma_i^-)-1\right].
\end{align}
Equal injection and removal rates leave the uniform product measure of density $1/2$ invariant. Following established conventions, the reservoir channel multiplicity $m_i$ equals $1$ at the two ends of a 1D chain and on every boundary site of a 2D square (including corners, matching Ref.~\cite{Causer2023}); on a 3D cube, $m_i$ counts outward boundary bonds, taking values $1$, $2$, and $3$ on face, edge, and corner sites, respectively.

\textit{Symmetrized Hermitian generator.}
For all reversible models above, detailed balance with respect to $\pi$ maps $W_s$ via $H_s=\Pi^{-1/2}W_s\Pi^{1/2}$ [$\Pi_{xx}=\pi(x)$] to a real symmetric operator. In KCMs, the off-diagonal flip term becomes $e^{-s}\sqrt{c(1-c)}(\sigma_i^++\sigma_i^-)$ while diagonal escape rates and facilitation factors remain unchanged; in the open SSEP, $\pi$ is uniform so $H_s=W_s^{\rm SSEP}$ directly. If $\psi_0$ denotes the normalized leading eigenvector of $H_s$, the product of left and right leading eigenvectors of $W_s$ gives the time-bulk configuration distribution $|\psi_0(x)|^2$, from which
\begin{equation}
P_s(n)=\sum_{x:\,n(x)=n}|\psi_0(x)|^2,\qquad k(s)=-\partial_s\theta(s),\qquad\chi(s)=\partial_s^2\theta(s),
\end{equation}
where $n(x)$ counts occupied mobile sites in KCMs and total particles in the open SSEP.

\textit{Current-biased driven open ASEP.}
To test driven dynamics without detailed balance, we consider the open ASEP on $L^d$ lattices ($d=2,3$). Particles hop forward along positive lattice axes at rate $p$ and backward at rate $q$ [$(p,q)=(0.9,0.1)$ in 2D~\cite{HelmsChan2020} and $(0.99,0.01)$ in 3D], while each outward boundary bond couples to a reservoir with injection and removal rates $1/2$. Biasing the integrated vector current by $\boldsymbol\lambda$ defines the non-Hermitian tilted generator
\begin{equation}
 W_{\boldsymbol\lambda}^{\rm ASEP}
 =\sum_x\sum_{a\in\mathcal A(x)}w_a(x)
 \left[e^{\boldsymbol\lambda\cdot\boldsymbol\nu_a}e_{x_a}e_x^T-e_xe_x^T\right],
\label{eq:asep-tilt}
\end{equation}
where $a\in\mathcal A(x)$ indexes allowed jumps $x\to x_a$ of rate $w_a(x)$ and vector current increment $\boldsymbol\nu_a$. Bulk hops along $+\mathbf e_\mu$ and $-\mathbf e_\mu$ carry $\boldsymbol\nu_a=+\mathbf e_\mu$ and $-\mathbf e_\mu$, respectively; boundary injections carry $+\mathbf e_\mu$ at the $\mu=1$ face and $-\mathbf e_\mu$ at the $\mu=L$ face, with opposite signs for removals. Fixing transverse bias $\lambda_y=-0.5$ in 2D ($\lambda_x\in[-0.50,0.50]$) and $\lambda_y=\lambda_z=-1$ in 3D ($\lambda_x\in[-0.50,0.95]$), scanning $\lambda_x$ yields the longitudinal current $J_x=\partial_{\lambda_x}\theta$ and susceptibility $\chi_x=\partial_{\lambda_x}^2\theta$ from the leading eigenvalue $\theta(\boldsymbol\lambda)$.

\section{Coupled matrix product states}\label{sec:S2}
Near a dynamical phase transition, single-state variational methods must simultaneously capture the internal correlations of distinct macroscopic phases and resolve their tiny spectral splittings---two tasks with vastly different energy scales. Coupled matrix product states (cpMPS) decouple these tasks: we first construct a low-dimensional variational basis of $m$ MPS components spanning the competing phases, and then diagonalize the exact MPO of the generator projected onto this $m$-dimensional subspace.

\textit{Variational ansatz and bond-dimension bound.}
Ordering the lattice sites along a common 1D path, cpMPS represents the leading state as a coherent superposition of $m$ MPS components,
\begin{equation}
\psi_s^{\mathrm{cpMPS}}(x)=\sum_{\alpha=1}^{m}c_\alpha(s)\,\phi_\alpha(x;s),
\qquad \mathbf{c}^\dagger S \mathbf{c}=1 ,
\label{eq:supp_cpmps_ansatz}
\end{equation}
where for configuration $x=(x_1,\ldots,x_{N})$,
\begin{equation}
\phi_\alpha(x;s)=A_{\alpha,1}^{x_1}(s) A_{\alpha,2}^{x_2}(s)
                    \cdots A_{\alpha,N}^{x_{N}}(s),
\qquad
S_{\alpha\beta}=\sum_x\phi_\alpha(x;s)^*\phi_\beta(x;s),
\label{eq:supp_cpmps_components}
\end{equation}
with open boundary bond dimensions equal to unity. Because the overlap matrix $S_{\alpha\beta}$ is contracted explicitly, the components need not be orthogonal and $|\psi_s^{\mathrm{cpMPS}}(x)|^2$ retains all cross terms exactly. Any superposition of the form~\eqref{eq:supp_cpmps_ansatz} can equivalently be embedded into a single MPS by placing the component tensors in block-diagonal form on interior sites, bounding the required virtual bond dimension across cut $b$ by
\begin{equation}
D_{\rm sum}^{(b)}\leq\sum_{\alpha=1}^m D_\alpha^{(b)} ,
\end{equation}
independently of the mixing amplitudes $c_\alpha$. Thus, whenever each pure phase has low entanglement (small $D_\alpha^{(b)}$), \textit{representing} a bimodal coexisting state requires only modest bond dimension; as shown in Sec.~\ref{sec:S3.3}, larger bond dimensions are needed only when one further requires the projected matrix elements of $H_s$ to determine the mixing weights across an exponentially small gap.

\textit{Spectral criterion and adaptive selection of $m$.}
Reduction to an $m$-dimensional subspace relies on a separation of scales at the top of the generator spectrum: $\theta_0\ge\theta_1\ge\cdots\ge\theta_{m-1}\gg\theta_m\ge\cdots$ (ordered by real part for non-Hermitian generators). Here the $m$ leading modes have an internal splitting $\Delta_{\rm in}=\theta_0-\theta_{m-1}$ much smaller than the outer gap $\Delta_{\rm out}=\theta_{m-1}-\theta_m$ separating them from excitations within each phase. Physically, $m$ counts the competing macroscopic phases or symmetry sectors ($m=2$ for binary coexistence or $\mathbb{Z}_2$ symmetry breaking, and $m=q$ at $q$-phase coexistence). In a model where $m$ is not known \textit{a priori}, it can be chosen adaptively by incrementing $m=1,2,3,\ldots$ until (i) the gap ratio $\Delta_{\rm out}/\Delta_{\rm in}$ exhibits a clear jump (for $m\ge 2$), and (ii) the full-space MPO residuals $r_j=\|(H_s-\theta_j)\psi_j\|$ and physical observables such as $P_s(n)$ stabilize under $m\to m+1$.

This spectral viewpoint also clarifies how cpMPS applies to both first-order and continuous transitions. At first-order coexistence (such as FA), intermediate phase-separated configurations carry an interface or escape penalty that creates a nucleation barrier (Sec.~\ref{sec:S3.2}). The two pure phases therefore form an isolated tunneling doublet with an exponentially small splitting $\Delta_{\rm in}\sim e^{-aN}$, well separated from higher excitations, so $m=2$ captures the transition cleanly. At a continuous transition (such as the open SSEP or the 2D Ising critical point), no barrier exists and low-lying modes accumulate algebraically as $\Delta\sim L^{-z}$. Even there, retaining $m=2$ removes competition between the two slowest modes, sharply lowers the leading eigenstate residual compared with single-state solvers (Sec.~\ref{sec:S5.2}), and directly yields the closing spectral gap $\Delta=\theta_0-\theta_1$. When multiple critical modes become nearly degenerate, $m$ and $D$ can be enlarged together.

\textit{Shared two-site sweep and physical seed augmentation.}
At $m=2$, we represent both states compactly in a shared block MPS: all tensors away from the orthogonality center share a single virtual basis of dimension at most $D$, while the active two-site center tensor carries the branch index $\alpha\in\{1,2\}$. (Below, $D$ always denotes this shared virtual bond cap, whereas $D_A,D_I$ and $D_{\rm phase}$ denote single-component caps when individual phases are compressed separately.) At each two-site sweep step, we extract the two highest eigenvectors of the effective local Hamiltonian and truncate the shared bond back to $D$ via an equal-weight singular-value decomposition---equivalently retaining the leading eigenvectors of the averaged reduced density matrix $\frac{1}{2}(\rho_1+\rho_2)$---so that the dominant phase cannot crowd out the weaker branch during compression.

During field scans across $s$, the converged pair at one field warm-starts the next. Far from the transition, however, the metastable phase drops below excitations within the dominant phase and would be lost by targeting the top two eigenstates alone. Before starting the sweeps at each new field, we therefore augment the propagated pair with a simple physical seed representing the competing phase: in KCMs, a compact low-occupation state generated by diagonalizing $H_s$ over configurations with a few allowed flips around the pinned corner; in the open SSEP, depleted and filled product states paired under particle--hole exchange. Projecting the MPO of $H_s$ onto this augmented span and keeping the two leading Ritz states initializes the block MPS sweep (biorthogonal propagation for the non-Hermitian ASEP is described in Sec.~\ref{sec:S6}). Beyond full field scans ($D=96$ in Fig.~2 of the Letter), the same subspace machinery enables fixed-subspace fine-grid scans across narrow FA coexistence (Sec.~\ref{sec:S3.5}), separate-anchor phase compression for projected-gap scaling down to $10^{-150}$ (Sec.~\ref{sec:S4.1}), exact particle--hole symmetrization in the SSEP (Sec.~\ref{sec:S5.1}), and $\mathbb{Z}_2$ sector targeting in 2D Ising transfer matrices (Sec.~\ref{sec:S7}).

\textit{Projected eigensolve and pure-phase rotation.}
After completing the sweeps at a given field, we contract the overlap matrix $S$ and the full-space MPO of $H_s$ in the converged basis to solve the $m\times m$ generalized eigenproblem
\begin{equation}
(H_{\mathrm{eff}})_{\alpha\beta}=\phi_\alpha^\dagger H_s\phi_\beta,
\qquad H_{\mathrm{eff}}\mathbf{c}_j=\theta_j S \mathbf{c}_j,
\qquad \mathbf{c}_i^\dagger S \mathbf{c}_j=\delta_{ij}.
\label{eq:supp_cpmps_projected}
\end{equation}
The top eigenvalue $\theta_0$ gives the SCGF $\theta(s)$ and $\mathbf{c}_0$ forms the leading eigenstate $\psi_0$, while $\mathbf{c}_1$ provides the orthogonal subleading state $\psi_1$ and spectral gap $\Delta=\theta_0-\theta_1$. Because exact eigenstates near coexistence or under exact symmetry breaking (such as $\mathbb{Z}_2$ symmetry in Sec.~\ref{sec:S7}) are coherent superpositions of pure phases, we extract the physical pure-phase basis in two steps from the orthonormal eigenbasis $\{\psi_0,\ldots,\psi_{m-1}\}$ [with $\Theta=\mathrm{diag}(\theta_0,\ldots,\theta_{m-1})$]: (i) contract and diagonalize the $m\times m$ matrix $Q_{jk}=\psi_j^\dagger\mathcal{O}\psi_k$ of a physical order parameter or phase projector $\mathcal{O}$ [writing $Q=U\,\mathrm{diag}(Q_1,\ldots,Q_m)\,U^\dagger$] to rotate into orthonormal pure-phase states $\phi_\alpha^{\rm ph}=\sum_j U_{j\alpha}\psi_j$; and (ii) transform the projected generator into this phase basis via $H_{\mathrm{eff}}^{\rm ph}=U^\dagger\Theta U$, whose diagonal and off-diagonal entries give the pure-phase energies and effective interphase couplings [reducing at $m=2$ to the detuning $\delta=(H_{\mathrm{eff}}^{\rm ph})_{II}-(H_{\mathrm{eff}}^{\rm ph})_{AA}$ and coupling $V=(H_{\mathrm{eff}}^{\rm ph})_{AI}$ in Eq.~(3) of the Letter]. In FA, choosing the low-occupation projector $\mathcal{O}=\mathbf{1}_{n\le 4}$ directly separates active and inactive phases and yields the low-occupation weight
\begin{equation}
 P_{\rm low}=\mathbf{c}_0^\dagger Q\mathbf{c}_0,\qquad Q_{\alpha\beta}=\phi_\alpha^\dagger\mathbf{1}_{n\le4}\phi_\beta .
 \label{eq:supp_plow}
\end{equation}

\FloatBarrier
\section{Resolving active--inactive coexistence in FA}\label{sec:S3}
\subsection{Insensitivity of the SCGF to phase weights}\label{sec:S3.1}
A central pitfall at first-order dynamical coexistence is that apparent convergence of the variational SCGF does not guarantee convergence of the eigenstate or its phase distribution. Expanding any normalized trial state $\psi$ in the exact eigenbasis $\{\psi_j\}$ of $H_s$ (with $\theta_0>\theta_1\ge\cdots$) gives the Rayleigh deficit
\begin{equation}
 \theta_0-R=\sum_{j>0}(\theta_0-\theta_j)|\psi_j^\dagger\psi|^2,\qquad R=\psi^\dagger H_s\psi .
\end{equation}
When $\psi$ lies within the quasi-degenerate two-phase subspace of gap $\Delta=\theta_0-\theta_1$, this relation reduces to $\theta_0-R=\Delta(1-F)$, where $F=|\psi_0^\dagger\psi|^2$ is the squared wave-function fidelity. At the coexistence midpoint, collapsing entirely onto a single pure phase loses half the wave-function weight ($1-F\simeq 0.5$) yet lowers the Rayleigh quotient by only $\Delta/2$. Because $\Delta$ vanishes exponentially with system volume in 2D and 3D FA (Sec.~\ref{sec:S4.1}), SCGF errors can easily fall below $10^{-5}$ per site even when one of the two coexisting phases is completely missing.

\subsection{Metastable trapping of single-state solvers beyond coexistence}\label{sec:S3.2}
Beyond method-specific limitations, such as local approximations in PEPS or sampling noise in neural network solvers, single-state trapping stems from the problem itself: intermediate configurations between the active and inactive phases incur an escape-rate penalty that creates a genuine variational nucleation barrier. Here we demonstrate this trapping in deterministic and stochastic solvers, prove analytically that the metastable active branch forms a strict local maximum in product-state space, and show how the two-phase cpMPS subspace eliminates the barrier.

\begin{figure}[!ht]
\centering\includegraphics[scale=0.92]{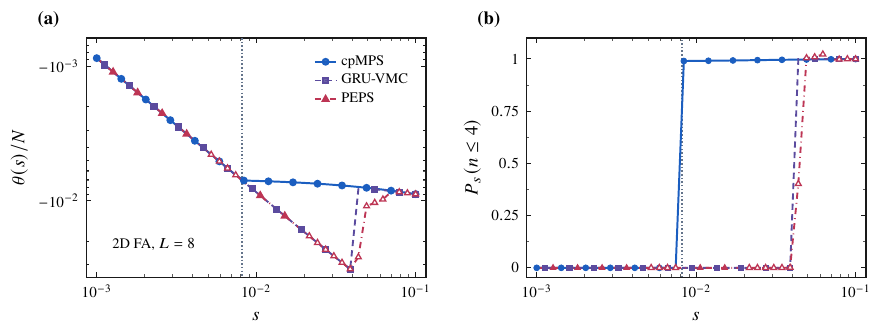}
\caption{Forward field scans of $8\times 8$ FA ($c=0.5$) comparing cpMPS, GRU-VMC, and simple-update PEPS. (a) Variational SCGF per site ($N=L^2$). (b) Low-occupation weight $P_s(n\le 4)$. Vertical dotted lines mark the coexistence midpoint $s^*$, and open triangles denote PEPS points where $\chi_{\rm env}=8$ and $16$ boundary contractions differ.}
\label{fig:fa_forward_scan}
\end{figure}

\textit{Hysteresis and forward-scan overshoot.}
Figure~\ref{fig:fa_forward_scan} compares forward scans in $s$ on the $8\times 8$ FA square ($c=0.5$, coexistence midpoint $s^*\approx 8.175\times 10^{-3}$) using cpMPS, GRU-VMC, and deterministic $D=6$ simple-update PEPS initialized in the uniform state at weak bias. Whereas cpMPS switches smoothly across $s^*$ ($P_{\rm low}=0.990$ already at $s=8.38\times 10^{-3}$), both single-state solvers overshoot far past the transition. In particular, deterministic PEPS remains locked in the active phase ($P_{\rm low}\sim 10^{-10}$) past $s=0.019$---incurring a large per-site SCGF deficit of $9.0\times 10^{-3}$ verified across boundary environment dimensions $\chi_{\rm env}=8$ and $16$---and jumps to the inactive branch only at $s\gtrsim 0.044$. Metastable trapping therefore persists even in purely deterministic local tensor updates free of sampling noise.

\textit{Entropic bias of uniform initializations.}
Cold starts at a fixed field suffer from a severe configuration-count asymmetry. On a 64-site lattice with one pinned spin ($63$ mobile sites) at $c=1/2$, an equal-amplitude uniform state places binomial probability $2^{-63}\sum_{n=0}^4 \binom{63}{n}=6.9\times10^{-14}$ in the low-occupation sector $n\leq4$. Consequently, on the $4^3$ cube right at the coexistence midpoint ($s^*\approx 0.0136$), a uniformly initialized GRU-VMC run (1000 Adam steps) drew zero low-occupation configurations among $2^{17}$ final samples ($P_{\rm low}<2.8\times10^{-5}$ at 95\% confidence), whereas initializing in the inactive sector kept all $2^{17}$ samples locked in $n\le 4$ (Fig.~3 of the Letter).

\textit{Strict local maximum and nucleation barrier in product-state space.}
To understand why gradient and local tensor updates cannot escape the active branch even well past $s^*$, consider a real site-factorized product state $\bigotimes_{i\ne i_0}(\cos a_i,\sin a_i)^T$ on $8\times 8$ FA at $c=1/2$, with pinned corner occupation $p_{i_0}=1$ and mobile occupations $p_i=\sin^2 a_i$. Its Rayleigh quotient is
\begin{equation}
R_{\rm prod}(\mathbf a)=\frac12\sum_{i\ne i_0}
\left(\sum_{j\sim i}p_j\right)\left(e^{-s}\sin(2a_i)-1\right).
\label{eq:fa_product_rayleigh}
\end{equation}
Because $e^{-s}\sin(2a_i)-1$ is maximized near $a_i=\pi/4$ ($p_i=1/2$) whenever the neighbor facilitation factor $\sum_{j\sim i}p_j$ is nonzero, depleting a single spin while its neighbors remain active ($p_j\approx 1/2$) forfeits off-diagonal flip amplitude without eliminating the diagonal escape penalty, lowering $R_{\rm prod}$. Escaping to the inactive state requires depleting a multi-site droplet simultaneously. Indeed, numerically optimizing all 63 angles from uniform initialization at $s=0.02$ (over $2.4\,s^*$) converges to a stationary active solution of mean occupation $0.490$ and total Rayleigh quotient $R_{\rm prod}=-1.098$ whose Hessian is strictly negative definite (largest eigenvalue $-1.92<0$, gradient norm $<10^{-14}$), separated by a finite barrier from the true inactive global maximum ($R_{\rm prod}=-0.568$, mean occupation $0.0070$).

\begin{figure}[!htb]
\centering\includegraphics[scale=0.92]{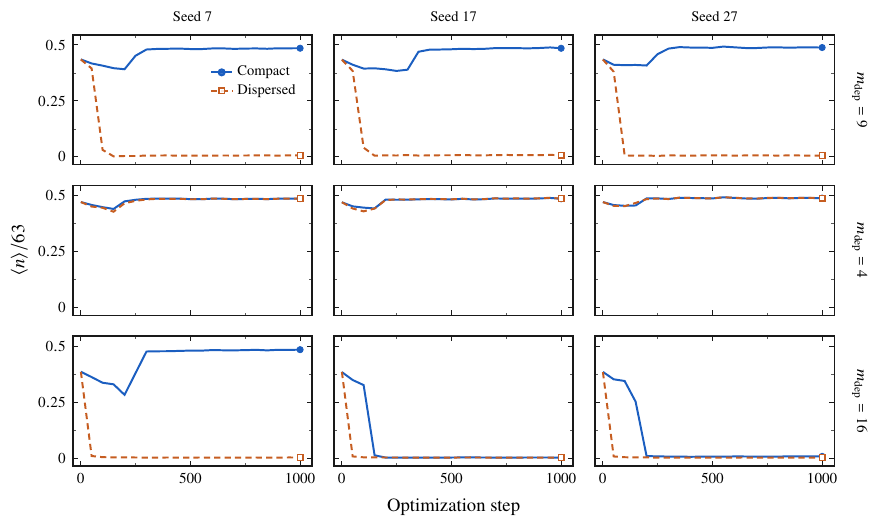}
\caption{Branch selection in GRU-VMC on $8\times 8$ FA ($c=0.5$, $s=0.02$) across three random seeds (columns) and initial depleted-site counts $m_{\rm dep}=9,4,16$ (rows). Solid and dashed curves denote compact and dispersed masks of size $m_{\rm dep}$, evaluated on $2048$ samples during training (lines) and $2^{14}$ at completion (symbols).}
\label{fig:seed_geometry}
\end{figure}

\begin{figure}[!ht]
\centering\includegraphics[scale=0.92]{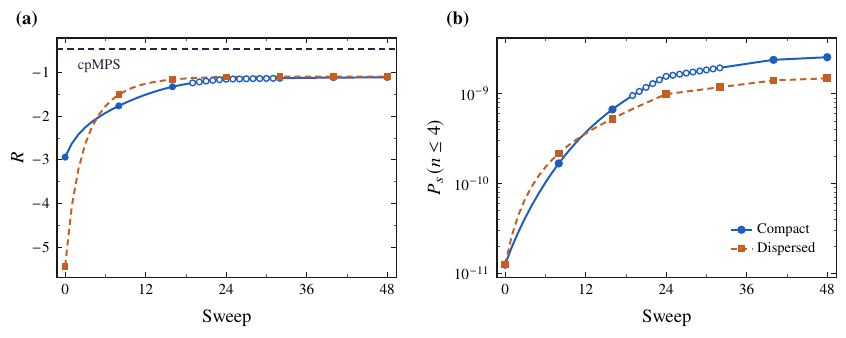}
\caption{Deterministic $D=6$ simple-update PEPS trajectories on $8\times 8$ FA at $s=0.02$ from the two $m_{\rm dep}=9$ masks of Fig.~\ref{fig:seed_geometry} ($\chi_{\rm env}=16$; open circles flag sweeps where $\chi_{\rm env}=8$ and $16$ differ), showing (a) Rayleigh quotient $R$ (dashed line: cpMPS) and (b) $P_s(n\le 4)$.}
\label{fig:fa_peps_fixed_field}
\end{figure}

\textit{Critical droplet tests in GRU-VMC and PEPS.}
We directly probed this nucleation barrier at $s=0.02$ on $8\times 8$ FA by initializing factorized states in which $m_{\rm dep}$ mobile sites are depleted to occupation probability $0.05$ (versus $0.5$ elsewhere), comparing compact square clusters against dispersed sites of the same count $m_{\rm dep}$ across three random seeds in GRU-VMC (Fig.~\ref{fig:seed_geometry}). Small depleted droplets ($m_{\rm dep}=4$) always relax back to the active local maximum, whereas large droplets ($m_{\rm dep}=16$) cross the barrier into the inactive phase in five of six runs. Right at the critical threshold $m_{\rm dep}=9$, spatial geometry tips the balance across every seed (compact masks stay active near $49\%$ occupation with $R\approx -1.10$, while dispersed masks escape to $<0.8\%$ occupation with $R\approx -0.56$). Initializing deterministic $D=6$ simple-update PEPS from the exact same two $m_{\rm dep}=9$ product states leaves both trajectories trapped on the active branch ($P_{\rm low}<3\times 10^{-9}$, $R\approx -1.11$; Fig.~\ref{fig:fa_peps_fixed_field}).

\textit{How the two-phase subspace eliminates the barrier.}
Instead of pushing a single state across intermediate droplet configurations in real space, cpMPS retains both orthonormalized phase states $\phi_A,\phi_I$ [choosing their relative sign so $V=(H_{\rm eff})_{AI}\ge 0$] in its variational span. Along their direct superposition $\psi(t)=\cos t\,\phi_A+\sin t\,\phi_I$, the Rayleigh quotient varies strictly smoothly as
\begin{equation}
R(t)-R(0)=\delta\sin^2 t+V\sin(2t),\qquad
\delta=(H_{\rm eff})_{II}-(H_{\rm eff})_{AA}.
\end{equation}
At the active state $t=0$, the slope is $2V\ge 0$ and the curvature is $2\delta$. As soon as $s>s^*$ ($\delta>0$), the negative curvature of the single-state landscape flips to positive curvature along the subspace mixing coordinate $t$, eliminating the nucleation barrier altogether and allowing the $2\times 2$ projected eigensolve to switch branches without hysteresis.

\subsection{Phase representation versus weight selection}\label{sec:S3.3}
Each pure phase of FA has very low entanglement, yet resolving the bimodal eigenstate at coexistence from $H_{\rm eff}$ requires noticeably larger bond dimensions on bigger lattices. Here we isolate these two effects and show that almost all wave-function error at moderate $D$ comes from detuning errors $\Delta\delta$ exceeding the exponentially small interphase coupling $|V|$, rather than from failing to represent either phase.

On the $5\times 5$ square at the exact ED midpoint ($s^*\approx 0.02473566$), single-state solvers miss one of the two peaks in $P_s(n)$, giving total variation distances $\frac12\sum_n|P(n)-P_{\rm ED}(n)|=0.497$ for both GRU-VMC and full-update PEPS ($P_{\rm low}=0.34\%$, $F=0.512$), compared with $9.3\times 10^{-4}$ for cpMPS already at $D=24$. To separate phase representation from weight selection, we rotated the exact $5\times 5$ ED doublet into pure-phase states $\phi_A,\phi_I$ via $Q=\mathbf{1}_{n\le 4}$ and compressed each phase independently to bond dimension $D_A=D_I$ (Table~\ref{tab:compression}). When the exact ED mixing weights are supplied externally, $D_A=D_I=4$ already achieves $F>0.999$ and $|P_{\rm low}-0.5|<0.01$; requiring $2\times 2$ Ritz diagonalization of $H_s$ to determine the weights autonomously raises the threshold moderately to $D_A=D_I=16$.

\begin{table}[!htb]
\centering\caption{Independent MPS compression of the exact ED active and inactive phase states on $5\times 5$ FA at the coexistence midpoint ($s^*\approx 0.02473566$), comparing squared fidelity $F$ and low-occupation weight $P_{\rm low}$ using exact ED weights, optimal span projection, and $2\times 2$ Ritz diagonalization of $H_s$.}\label{tab:compression}
\suppTableStyle
\begin{tabular}{rrrrrr}\toprule
$D_A=D_I$ & $F_{\rm supplied}$ & $P_{\rm low}^{\rm supplied}$ & $F_{\rm max,span}$ & $F_{\rm Ritz}$ & $P_{\rm low}^{\rm Ritz}$\\\midrule
4 & 0.999164 & 0.501640 & 0.999166 & 0.910279 & 0.218055 \\
8 & 0.999953 & 0.499892 & 0.999953 & 0.998208 & 0.458700 \\
16 & 0.999998 & 0.500007 & 0.999998 & 0.999996 & 0.498752 \\
32 & 1.000000 & 0.500000 & 1.000000 & 1.000000 & 0.499971 \\
64 & 1.000000 & 0.500000 & 1.000000 & 1.000000 & 0.500000 \\
\bottomrule\end{tabular}\end{table}

The separation between representation and weight selection widens sharply on larger lattices because [Eq.~(3) of the Letter]
\begin{equation}
 |c_I|^2=\frac12\left(1+\frac{\delta}{\sqrt{\delta^2+4|V|^2}}\right),\qquad
 P_{\rm low}=Q_A(1-|c_I|^2)+Q_I|c_I|^2 ,
\end{equation}
is sensitive to the ratio $\delta/(2|V|)$. Repeating the per-phase compression test on $8\times 8$ FA ($s^*\approx 0.008174945$) against converged reference phase states, fixed weights again reach $F\ge 0.999$ and $|\Delta P_{\rm low}|\le 0.01$ at $D_A=D_I=4$. At $D_A=D_I=32$, the two-state span already captures the true eigenstate to $1-F_{\rm max,span}=8.5\times 10^{-8}$, yet Ritz projection yields $F_{\rm Ritz}=0.509$ ($|c_I|^2=0.03\%$) because the truncation error in the detuning, $|\Delta\delta|=6.7\times 10^{-7}$, overwhelms the coupling $|V|=1.13\times 10^{-8}$ (while $|V|$ itself is accurate to $1.3\times 10^{-10}$). Indeed, replacing only $|V|$ by its converged reference value leaves $|c_I|^2=0.03\%$ unchanged, whereas replacing only $\delta$ immediately restores $|c_I|^2=50.8\%$. Resolving $\delta$ well below $|V|$ so that Ritz projection meets the same $F\ge 0.999$ criterion requires $D_A=D_I=160$ ($|\Delta\delta|=2.2\times 10^{-10}\ll |V|$).

For 64-site benchmarks beyond ED, we certify wave-function convergence against high-$D$ cpMPS references on $8^2$ ($D=2048$ at $s=0.008174944792$, MPO residual $r_0=3.5\times 10^{-7}$, $P_{\rm ref}=0.503664$) and on $4^3$ ($D=640$ at $s=0.013604304053$, $P_{\rm ref}=0.499815$). In the Fig.~3 scan on $4^3$ ($s^*=0.013604304069$), $P_{\rm low}$ converges consistently from $0.478$ at $D=512$ to $0.509$ and $0.511$ at $D=1024$ and $2048$. Applying the Cauchy--Schwarz inequality across the $n\le 4$ and $n>4$ sectors bounds the fidelity of any state of weight $P_{\rm low}$ against a reference of weight $P_{\rm ref}$ by
\begin{equation}
 F\le F_{\max}(P_{\rm low},P_{\rm ref})=\left[\sqrt{P_{\rm low}P_{\rm ref}}+\sqrt{(1-P_{\rm low})(1-P_{\rm ref})}\right]^2 .
\end{equation}
Table~\ref{tab:weightfidelity} shows that this pure weight-mismatch bound $1-F_{\max}$ accounts for $\eta=(1-F_{\max})/(1-F)\ge 98.0\%$ of the total infidelity on $8^2$ and $\ge 99.8\%$ on $4^3$, confirming that each phase is already accurately represented at moderate $D$.

\begin{table}[!htb]
\caption{Wave-function fidelity against high-$D$ cpMPS references ($D=2048$ on $8^2$ at $s=0.008174944792$; $D=640$ on $4^3$ at $s=0.013604304053$), decomposing total infidelity into the weight-mismatch bound $1-F_{\max}$ and intra-sector residual $F_{\max}-F$, with $\eta=(1-F_{\max})/(1-F)$.}\label{tab:weightfidelity}
\centering
\suppTableStyle
\begin{tabular}{lrrrrrrr}\toprule
Lattice & $D$ & $P_{\rm low}$ & $P_{\rm ref}$ & $F$ & $F_{\max}$ & $F_{\max}-F$ & $\eta$\\\midrule
$8^2$ & 128 & 0.388921 & 0.503664 & 0.986433 & 0.986678206 & $2.45\times10^{-4}$ & 98.19\% \\
$8^2$ & 256 & 0.500271 & 0.503664 & 0.999988 & 0.999988490 & $2.37\times10^{-7}$ & 97.99\% \\
$8^2$ & 2048 & 0.503664 & 0.503664 & 1 (ref.) & 1 & 0 & --- \\
\addlinespace[4pt]
$4^3$ & 128 & 0.007334 & 0.499815 & 0.584862411 & 0.585507719 & $6.45\times10^{-4}$ & 99.84\% \\
$4^3$ & 256 & 0.133250 & 0.499815 & 0.839661073 & 0.839980529 & $3.19\times10^{-4}$ & 99.80\% \\
$4^3$ & 640 & 0.499815 & 0.499815 & 1 (ref.) & 1 & 0 & --- \\
\bottomrule\end{tabular}
\end{table}

\subsection{Ablation of two-state coupling and physical seeding}\label{sec:S3.4}
\begin{figure}[!htb]
\centering\includegraphics[scale=0.92]{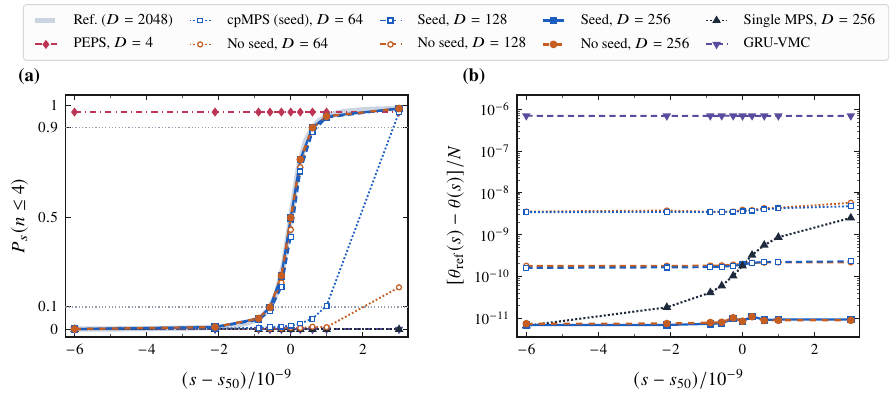}
\caption{Controlled coexistence-window ablation on $8\times 8$ FA ($c=0.5$). (a) Low-occupation weight $P_s(n\le 4)$ comparing the $D=2048$ reference against seeded and unseeded two-state MPS ($D=64,128,256$), single-state MPS ($D=256$), simple-update PEPS ($D=4$), and GRU-VMC; dotted lines mark $10\%$ and $90\%$. (b) Per-site SCGF deficit $[\theta_{\rm ref}(s)-\theta(s)]/N$ (PEPS lies off scale at $3.5\times 10^{-2}$).}
\label{fig:fa-ablation}
\end{figure}

Because cpMPS maps 2D and 3D lattices onto a 1D chain while introducing both two-state coupling ($m=2$) and physical seeding, a natural question is which ingredient actually resolves coexistence. To answer this cleanly, we performed a controlled fixed-field comparison across ten fields spanning the $8\times 8$ FA coexistence window, $(s-s_{50})/10^{-9}\in[-6,3]$ ($s_{50}=0.008174944789$ from the $D=2048$ reference; Fig.~\ref{fig:fa-ablation}). At each field independently, we ran: (i) single-state MPS ($m=1$) on the identical 1D site ordering from a uniform start; (ii) unseeded two-state MPS ($m=2$) initialized from the uniform state plus a random orthogonal MPS; (iii) seeded cpMPS ($m=2$) initialized from the uniform state plus the corner low-occupation seed (six round-trip sweeps at $D=24,64,128,256$ for all MPS runs); alongside (iv) $D=4$ simple-update PEPS (400 sweeps, evaluated with boundary bond $\chi_{\rm env}=100$) and (v) width-128 GRU-VMC (1000 Adam updates, $2^{15}$ evaluation samples).

Figure~\ref{fig:fa-ablation} establishes two clear conclusions. First, the 1D MPS mapping by itself does not resolve coexistence: single-state MPS ($m=1$) remains trapped in the active phase ($P_{\rm low}\sim 10^{-12}$) all the way up to $D=256$, failing to switch branches for $s>s_{50}$ just like single-state PEPS ($P_{\rm low}\approx 0.97$) and GRU-VMC ($P_{\rm low}\approx 0$). Two-state coupling ($m=2$) is therefore indispensable. Second, physical seeding accelerates inactive-branch capture at small bond dimension, but is not required once $D$ resolves the detuning: on the inactive side ($s-s_{50}=3\times 10^{-9}$), unseeded two-state MPS reaches only $P_{\rm low}=0.19$ at $D=64$ whereas seeded cpMPS already captures the inactive phase at $D=24$--$64$ ($P_{\rm low}\ge 0.97$); by $D=128$--$256$, both seeded and unseeded two-state MPS collapse onto the exact same $D=2048$ reference crossover across the entire window ($P_{\rm low}=49.8\%$ and $49.6\%$ at $s_{50}$ for $D=256$, with per-site SCGF deficits below $1.1\times 10^{-11}$).

\subsection{Fine-grid coexistence width and local susceptibility peaks}\label{sec:S3.5}
\begin{figure}[!htb]\centering\includegraphics[scale=0.88]{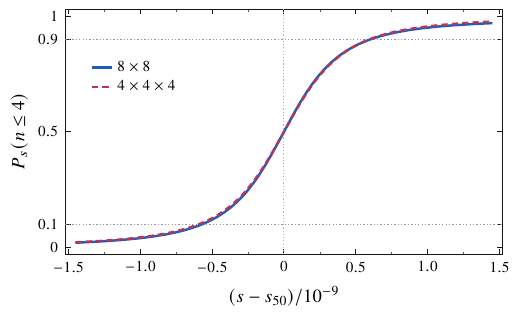}
\caption{Low-occupation probability $P_{\rm low}=P_s(n\le 4)$ across the narrow coexistence window on $8^2$ and $4^3$ FA lattices ($N=64$), centered at each subspace's half-weight field $s_{50}$. Horizontal dotted lines mark the $10\%$ and $90\%$ thresholds defining the coexistence width $s_{90}-s_{10}$.}\label{fig:fa-weights}
\end{figure}

\begin{figure}[!htb]\centering\includegraphics[scale=0.88]{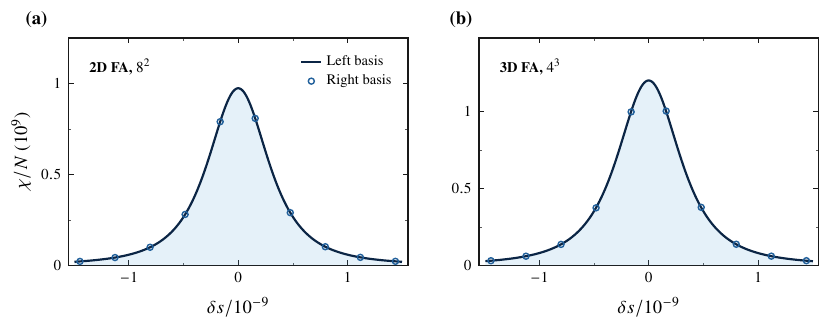}
\caption{Local projected susceptibility $\chi/N=\partial_s^2\theta_0/N$ across the narrow coexistence window versus field offset $\delta s$ from the peak on (a) $8^2$ and (b) $4^3$ FA lattices ($c=0.5$), evaluated by diagonalizing $H_{\rm eff}(s)$ in fixed two-phase subspaces prepared from opposite sides of the crossing (solid curve versus open circles).}\label{fig:fa-local-peaks}
\end{figure}

Because the pure-phase MPS components vary negligibly across a field interval of width $\sim 10^{-9}$, fixing a single converged two-phase basis near the crossing and diagonalizing the $2\times 2$ matrix $H_{\rm eff}(s)$ on an arbitrarily fine grid resolves the entire coexistence crossover without additional MPS sweeps (single-field GPU optimization wall times are reported in Table~I of the End Matter). Figures~\ref{fig:fa-weights} and~\ref{fig:fa-local-peaks} show the resulting occupation crossover and local susceptibility peaks $\chi/N=\partial_s^2\theta_0/N\sim 10^9$ on both $8^2$ and $4^3$ lattices ($N=64$), confirming complete agreement between subspaces prepared from opposite sides of the transition. Defining $s_p$ by $P_{\rm low}(s_p)=p/100$, the $10\%$--$90\%$ coexistence width $s_{90}-s_{10}$ is $1.171\times 10^{-9}$ on $8^2$ and $1.188\times 10^{-9}$ on $4^3$ (consistent to five significant digits across both preparation directions and $D=512,640$). At equal volume $N=64$, higher coordination in 3D increases both the minimum gap ($2|V|=3.03\times 10^{-8}$ vs.\ $2.27\times 10^{-8}$) and the detuning slope ($|\partial_s\delta|=68.4$ vs.\ $53.1$), which nearly cancel in the width ratio $2|V|/|\partial_s\delta|$.

\FloatBarrier
\section{Additional field scans, projected-gap scaling, and boundary corrections}\label{sec:S4}
This section provides the full field-scan curves and power-law fits underlying the transition-field scaling exponents summarized in Tables~II and~III of the End Matter, followed by analytical and numerical derivations of the dimensional dependence of the FA coexistence gap and the open-boundary $1-1/L$ surface shift.

On a discrete field grid $\{s_i\}$, we measure the activity $k(s_i)=-\psi_0^{\dagger}(\partial_s H_s)\psi_0$ directly by MPO contraction at each point. The interval-averaged susceptibility $\bar\chi_i=[k(s_i)-k(s_{i+1})]/(s_{i+1}-s_i)$ therefore captures the full integrated activity drop even when the grid spacing is much wider than the coexistence window, whereas the local curvature $\chi=\partial_s^2\theta_0$ evaluated on a fine grid in a fixed two-phase subspace resolves the avoided crossing itself (Sec.~\ref{sec:S3.5}). Along the nearly flat post-transition inactive branch of KCMs, tiny point-to-point optimization variations can introduce finite-difference noise into $-\Delta k/\Delta s$; projecting $H_s$ onto a common multi-field subspace spanned by converged states across the scan eliminates this jitter completely without altering any susceptibility peak interval.

\begin{figure}[!htb]\centering\includegraphics[width=\textwidth]{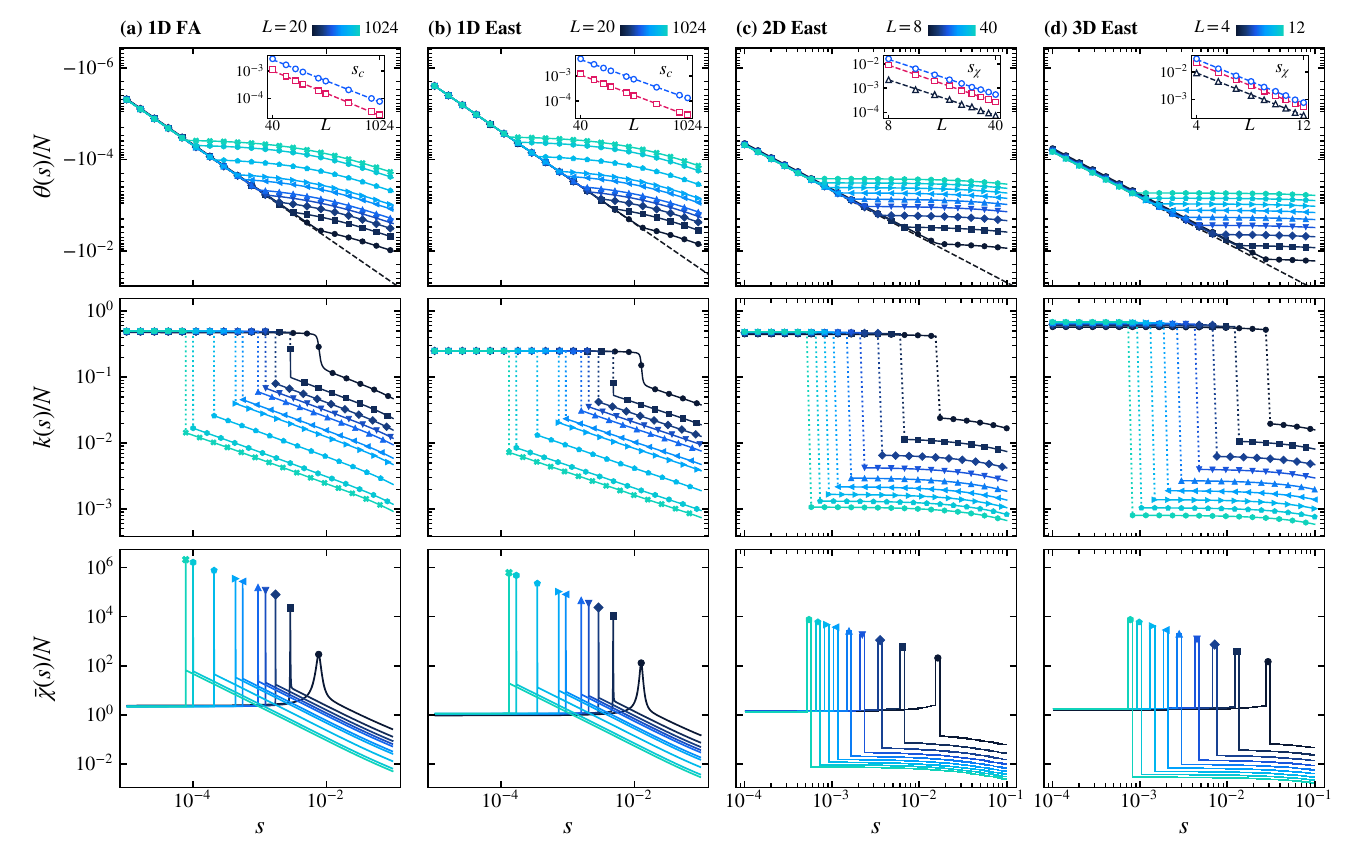}
\caption{\label{fig:kcm-observables}Activity fluctuations in 1D open FA and 1D, 2D, and 3D East models at $c=0.5$. Rows show $\theta(s)/N$, $k(s)/N$, and $\bar\chi(s)/N=-\Delta k/(N\Delta s)$, with peak intervals marked by symbols and weak-field linear guides in dashed lines. Insets plot $s_c$ versus $L$ at $c=0.5$ (circles), $0.3$ (squares), and $0.1$ (triangles) with power-law fits.}
\end{figure}

\begin{figure}[!htb]\centering\includegraphics[scale=0.90]{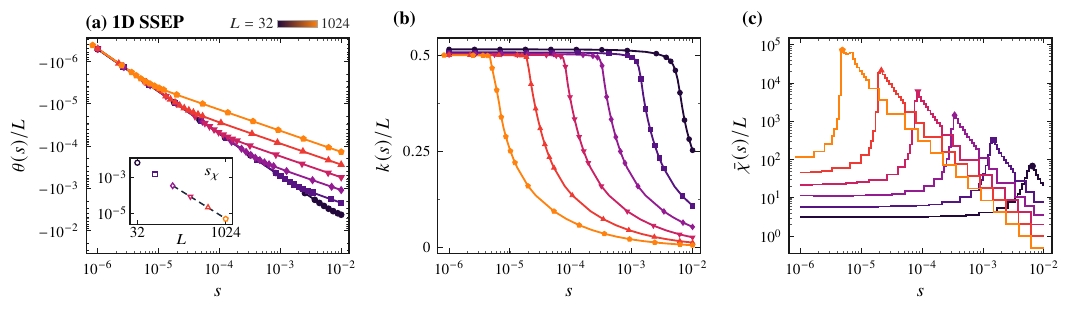}
\caption{\label{fig:ssep-1d-chain}Activity fluctuations in the 1D open SSEP chain ($D=96$, $L=32$--$1024$), showing (a) $\theta(s)/L$ (inset: $s_\chi$ versus $L$ with $L^{-p}$ fit over $L=128$--$1024$), (b) $k(s)/L$, and (c) $\bar\chi(s)/L$.}
\end{figure}

\begin{figure}[!htb]\centering\includegraphics[width=\textwidth]{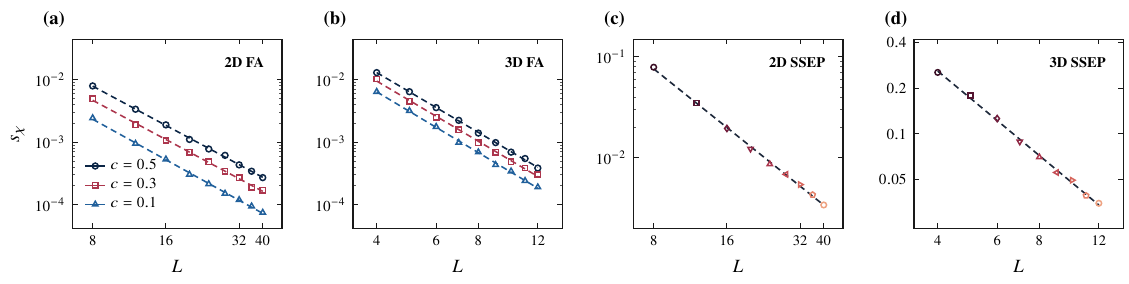}
\caption{\label{fig:fa-ssep-scaling}Finite-size scaling of transition fields $s_\chi$ versus $L$ from Fig.~2 of the Letter for (a) 2D FA and (b) 3D FA at $c=0.5,0.3,0.1$, and for (c) 2D open SSEP and (d) 3D open SSEP (dashed lines: power-law fits).}
\end{figure}

Figure~\ref{fig:kcm-observables} displays the full cpMPS scans for the 1D open FA chain and the 1D, 2D, and 3D East models at $c=0.5$, complementing the 2D and 3D FA scans in Fig.~2 of the Letter (on $8\times 8$ East, the minimum projected gaps are $2.0\times 10^{-4}$ at $c=0.3$ and $9.3\times 10^{-8}$ at $c=0.5$). Figure~\ref{fig:ssep-1d-chain} shows the corresponding 1D open SSEP chain scans ($L=32$--$1024$), whose susceptibility peak midpoints at $L=128,256,512,1024$ ($s_\chi=3.41\times10^{-4}$, $8.51\times10^{-5}$, $2.13\times10^{-5}$, and $4.88\times10^{-6}$) give the diffusive fit $s_\chi\propto L^{-2.04}$ (grid bracket $[1.99,2.09]$). Figure~\ref{fig:fa-ssep-scaling} shows the log-log transition-field fits extracted from Fig.~2 of the Letter for 2D/3D FA ($c=0.5,0.3,0.1$) and 2D/3D open SSEP; for the low-density $c=0.1$ KCM curves not tabulated in Table~II, fitting $s_\chi\propto N^{-\alpha_{\rm eff}}$ over $N\ge 100$ gives $\alpha_{\rm eff}=1.27$, $1.06$, and $1.07$ in 1D, 2D, and 3D FA, and $1.24$, $1.00$, and $1.07$ in 1D, 2D, and 3D East.

\subsection{Projected-gap volume scaling in 1D, 2D, and 3D FA}\label{sec:S4.1}
\begin{figure}[!htb]\centering\includegraphics[scale=0.92]{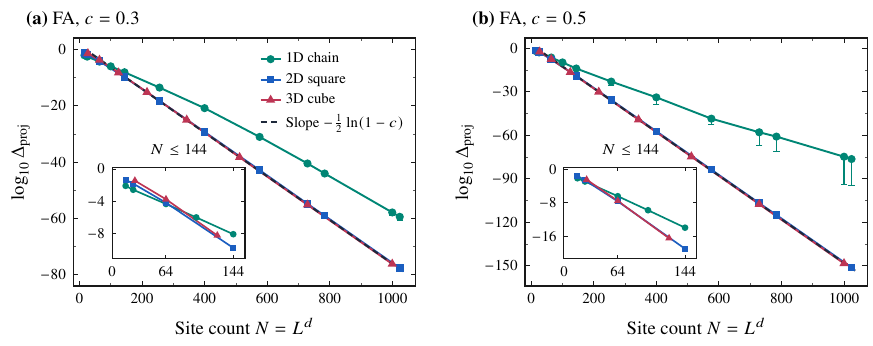}
\caption{Minimum projected gap $\Delta_{\rm proj}=2|V|$ versus $N=L^d$ in 1D, 2D, and 3D FA at (a) $c=0.3$ and (b) $c=0.5$ ($D_{\rm phase}=48$ in 2D/3D, $D=30$--$32$ in 1D; ED at smallest sizes; bars span tested bond caps). Dashed lines show $\Delta_{\rm proj}\propto e^{-aN}$ with $a=-\frac{1}{2}\ln(1-c)$; insets zoom in on $N\le 144$.}\label{fig:fa-phase-gap}
\end{figure}

Why is FA phase coexistence dramatically harder to resolve in 2D and 3D than in 1D chains of equal site count $N$? Figure~\ref{fig:fa-phase-gap} answers this directly by tracking the minimum projected active--inactive gap $\Delta_{\rm proj}=2|V|$ across 1D, 2D, and 3D lattices down to $\Delta_{\rm proj}\sim 10^{-150}$.

Physically, the dimensional contrast stems from the cost of an active--inactive interface. In $d\ge 2$, expanding an active droplet around the pinned corner spin incurs an escape-rate penalty proportional to its surface area, keeping the inactive state $\phi_I$ tightly localized near the corner. Approximating $\phi_A$ by the equilibrium active product state and $\phi_I$ by the empty state with one pinned corner ($E_I=\phi_I^\dagger H_s\phi_I$) gives overlap $\phi_A^\dagger\phi_I=(1-c)^{(N-1)/2}$. Because $(H_s-E_I)\phi_I$ excites only the $d$ nearest neighbors of the pinned corner with amplitude $e^{-s}\sqrt{c(1-c)}$, the interphase coupling obeys $\phi_A^\dagger(H_s-E_I)\phi_I = d\,e^{-s}c\,(1-c)^{(N-1)/2}$, predicting exponential volume scaling $\Delta_{\rm proj}\propto e^{-aN}$ with rate $a=-\frac{1}{2}\ln(1-c)$ ($0.1783$ at $c=0.3$ and $0.3466$ at $c=0.5$), while local corner dressing renormalizes only the $O(1)$ prefactor. By contrast, in a 1D chain an active--inactive domain wall is a single point of $O(1)$ escape cost; its broad spatial fluctuations at small $s^*$ vastly enhance the interphase overlap, yielding much slower decay ($a=0.132$ at $c=0.3$ and $0.167$ at $c=0.5$, so even with one pinned end, $\Delta_{\rm proj}\simeq 10^{-58}$ at $N=729,c=0.5$ remains nearly 50 orders of magnitude larger than on $27^2$ and $9^3$ lattices).

Numerically, to measure $\Delta_{\rm proj}$ down to $\sim 10^{-150}$ in standard IEEE-754 double precision without catastrophic cancellation between extensive diagonal energies, we optimize the active and inactive MPS separately at flanking anchor fields ($D_{\rm phase}=48$ in 2D/3D, $D=30$--$32$ in 1D) and decompose $H(s)=H(s_0)+(e^{s_0-s}-1)J$ into its anchor value and off-diagonal jump part $J$. Minimizing the orthonormalized $2\times 2$ gap analytically over $x=e^{s_0-s}-1$ gives the cancellation-free cross product $|\Delta H\,\Delta J_{AI}-\Delta J\,\Delta H_{AI}|/\sqrt{(\Delta J)^2+|\Delta J_{AI}|^2}$ (where $\Delta H=H_{II}-H_{AA}$, $\Delta H_{AI}=2H_{AI}$, and likewise for $J$), matching arbitrary-precision arithmetic to $3.3\times 10^{-16}$ relative accuracy. Fitting $\ln\Delta_{\rm proj}=b-aN$ over $N\ge 500$ gives $a=0.1785$ (2D) and $0.1786$ (3D) at $c=0.3$, and $a=0.3464$ (2D) and $0.3474$ (3D) at $c=0.5$ ($0.1767,0.1785$ and $0.3449,0.3468$ over all $N\ge 64$), in quantitative agreement with $-\frac{1}{2}\ln(1-c)$.

\subsection{Open-boundary surface correction in FA}\label{sec:S4.2}
In both previous studies and Table~II, fitted finite-size exponents in $s_\chi\propto L^{-p}$ slightly exceed the spatial dimension $d$ ($p\approx 2.08$ in 2D and $3.18$ in 3D at $c=0.5$). This apparent excess arises from missing nearest-neighbor bonds at open boundaries.

\begin{figure}[!htb]\centering
\includegraphics[scale=0.92]{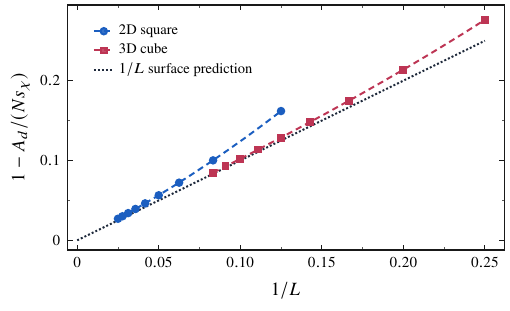}
\caption{Open-boundary finite-size shift in 2D and 3D FA at $c=0.5$, using $A_d$ fixed independently from zero-field phase costs. The dotted line shows the parameter-free unit-slope surface prediction $1/L$, and dashed curves include the subleading $b_d/L^d$ fit.}\label{fig:fa-surface}
\end{figure}

An open $d$-dimensional hypercube has $dL^{d-1}(L-1)=dN(1-1/L)$ undirected bonds. Under additive facilitation at equilibrium, each interior bond contributes two directed flip channels of mean rate $2c^2(1-c)$, giving bulk activity density $k_{\rm bulk}=4dc^2(1-c)$ and total equilibrium activity $k_{\rm bulk}N(1-1/L)$ up to $O(1)$ corner terms. Because coexistence occurs where the bias gain $s\,k_{\rm bulk}N(1-1/L)$ balances the $O(1)$ zero-field escape cost $\Delta C$ of the pinned corner in the inactive phase, the transition field shifts upward at finite $L$ as $s_\chi\simeq A_d/[N(1-1/L)]$ with $A_d=\Delta C/k_{\rm bulk}$. Fixing $A_d$ independently from zero-field phase-cost differences at intermediate sizes ($A_2=0.4385$ from $L=20,24,28$ and $A_3=0.6302$ from $L=8,9,10$ at $c=0.5$) and fitting
\begin{equation}
1-\frac{A_d}{N s_\chi}=\frac{a_d}{L}+\frac{b_d}{N}
\end{equation}
with zero intercept across all nine 2D squares ($L=8$--$40$) and nine 3D cubes ($L=4$--$12$) yields $a_2=1.020$ and $a_3=1.005$ (Fig.~\ref{fig:fa-surface}), confirming the parameter-free unit-slope surface law $a_d=1$ (stable within $0.96$--$1.06$ under size-range or subleading-term variations).

\FloatBarrier
\section{Open SSEP: symmetry, solver benchmark, and spectral gap scaling}\label{sec:S5}
\subsection{Particle--hole symmetry and boundary occupation ratios}\label{sec:S5.1}
\begin{figure}[!htb]
 \centering
 \includegraphics[scale=1.0]{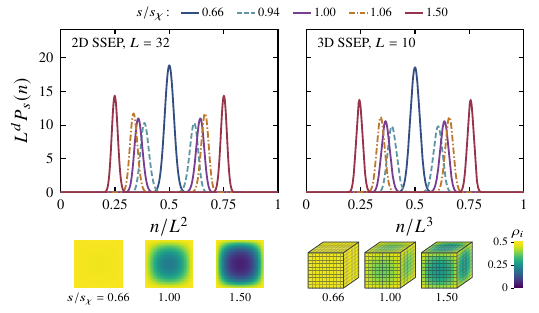}
 \caption{Rescaled particle-number distributions $L^d P_s(n)$ in the open SSEP on $32^2$ (left) and $10^3$ (right) lattices in the $C$-even leading state ($D=96$) at five ratios $s/s_\chi$. Bottom panels show conditional local occupations $\rho_i^{<}$ ($n<L^d/2$) at $s/s_\chi=0.66,1.00,1.50$.}
 \label{fig:ssep-density}
\end{figure}

Unlike FA, where coexistence pits two asymmetric phases across an exponentially narrow window, equal reservoir injection and removal rates in the open SSEP enforce exact global particle--hole symmetry $C$ ($n_i\leftrightarrow 1-n_i$, $[W_s^{\rm SSEP},C]=0$) at all fields $s$. Swapping the two physical-index slices of every tensor in a single density-branch MPS $\phi$ constructs its symmetry partner $C\phi$ at the same bond dimension, and $(\phi+C\phi)/\|\phi+C\phi\|$ forms the exact $C$-even leading state ($D=96$ in Fig.~2 of the Letter). Symmetry pins the mean particle number to $\langle n\rangle_s=N/2$ and enforces $P_s(n)=P_s(N-n)$, so the continuous transition manifests as a symmetric bimodal splitting of $P_s(n)$ into particle-poor ($n<N/2$) and particle-rich ($n>N/2$) branches (Fig.~\ref{fig:ssep-density}). Conditioning on the particle-poor sector $n<N/2$ defines the local branch density profile in the bottom panels of Fig.~\ref{fig:ssep-density},
\begin{equation}
 \rho_i^{<}=
 \frac{\sum_{x:\,n(x)<N/2}x_i|\psi_0(x)|^2}
 {\sum_{x:\,n(x)<N/2}|\psi_0(x)|^2},
\end{equation}
with $\rho_i^{>}=1-\rho_i^{<}$ in the rich sector. At finite $L$, bimodal curvature in $P_s(n)$ sets in slightly below the susceptibility peak (near $s/s_\chi\approx 0.94$); the two crossovers merge as $L\to\infty$.

\begin{figure}[!htb]
\centering\includegraphics[scale=0.92]{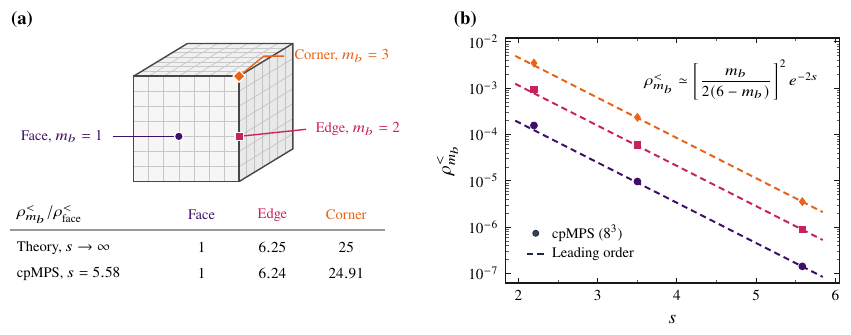}
\caption{Conditional boundary occupations $\rho_{m_b}^{<}$ ($n<256$) in the $8^3$ open SSEP ($D=96$): (a) face ($m_b=1$), edge ($m_b=2$), and corner ($m_b=3$) classes and their ratios at $s=5.58$ versus the asymptotic $1:6.25:25$ prediction; (b) mean occupations versus $s$ (symbols) compared with Eq.~\eqref{eq:ssep-strong-bias} (dashed lines).}
\label{fig:ssep-boundary-occupations}
\end{figure}

\textit{Parameter-free 3D boundary occupation ratios at strong bias.}
Although unconditional site densities equal $1/2$ everywhere by symmetry, $\rho_i^{<}$ at large $s$ provides a sharp analytical test of 3D cpMPS accuracy through boundary reservoir connectivity. Perturbing in $e^{-s}\ll 1$ around the empty lattice on a 3D cube, a boundary site coupled to $m_b$ outward reservoir bonds has tilted one-particle injection amplitude $\frac{1}{2}m_b e^{-s}$. Because equal injection and removal rates contribute identically to the diagonal reservoir escape rate whether the site is empty or occupied, placing one particle on that site increases the escape rate solely via its $6-m_b$ vacant interior neighbors, yielding first-order wave-function amplitude $m_b e^{-s}/[2(6-m_b)]$ and conditional occupation
\begin{equation}
 \rho_{m_b}^{<}(s)=\left[\frac{m_b}{2(6-m_b)}\right]^2 e^{-2s}+o(e^{-2s}).
 \label{eq:ssep-strong-bias}
\end{equation}
Face ($m_b=1$), edge ($m_b=2$), and corner ($m_b=3$) sites must therefore approach the parameter-free occupation ratio $1:6.25:25$. Direct contraction of our $D=96$ cpMPS on the $8^3$ cube at $s=5.58$ gives $1:6.24:24.91$ and tracks Eq.~\eqref{eq:ssep-strong-bias} across strong bias without any fitted parameters (Fig.~\ref{fig:ssep-boundary-occupations}).

\subsection{Solver benchmark in the open SSEP}\label{sec:S5.2}
Even at a continuous transition without a discontinuous jump, competition between the emerging particle-poor and particle-rich branches degrades single-state optimization. Table~\ref{tab:ssep-benchmark} compares cpMPS against single-state MPS, simple-update PEPS, and GRU-VMC near the susceptibility peak of the 2D ($8^2$, $s\approx 0.07920$) and 3D ($4^3$, $s\approx 0.25413$) open SSEP. While single-state solvers match $\theta_0/N$ to within $10^{-4}$--$10^{-3}$ per site, they leave large full-space MPO residuals $r_0=\|(H_s-\theta_0)\psi_0\|\in[0.10,0.57]$. At the exact same bond dimension, cpMPS reduces $r_0$ by a factor of $87$ in 2D ($1.18\times 10^{-3}$ vs.\ $1.03\times 10^{-1}$ at $D=128$) and by a factor of $45$ in 3D ($1.28\times 10^{-2}$ vs.\ $5.74\times 10^{-1}$ at $D=512$).

\begin{table}[!htb]
\centering
\caption{Fixed-field benchmark in the open SSEP on (a) $8^2$ ($s=0.07920164$) and (b) $4^3$ ($s=0.25413430$), reporting $\theta/N$ and full-space residual $r_0=\|(H_s-\theta_0)\psi_0\|$ (parentheses: GRU-VMC sampling standard errors; $D=4$ simple-update PEPS is evaluated with boundary bond $\chi_{\rm env}=100$ without MPO residual). At $D=2048$ in 2D, $\langle H_s^2\rangle-\theta_0^2$ reaches the double-precision floor (central Schmidt tail norm $\approx 1.7\times 10^{-8}$).}\label{tab:ssep-benchmark}
\suppTableStyle
\begin{tabular*}{\linewidth}{@{\extracolsep{\fill}}lccc@{}}
\toprule
Method & $D$ / size & $\theta/N$ & Residual $r_0$\\
\midrule
\multicolumn{4}{@{}l}{(a) 2D open SSEP, $L=8$ ($s=0.07920164$)}\\
\addlinespace[4pt]
PEPS (SU) & $D=4$ & $-0.08087239$ & ---\\
GRU-VMC & $1\times 128$ & $-0.08198153$ & $0.2468(18)$\\
MPS (single-state) & $128$ & $-0.08083986$ & $1.03\times 10^{-1}$\\
\addlinespace[2pt]
\multirow{8}{*}{cpMPS} & $32$ & $-0.08073048$ & $1.68\times 10^{-2}$\\
 & $64$ & $-0.08072987$ & $5.12\times 10^{-3}$\\
 & $96$ & $-0.08072983$ & $2.31\times 10^{-3}$\\
 & $128$ & $-0.08072982$ & $1.18\times 10^{-3}$\\
 & $256$ & $-0.08072982$ & $2.02\times 10^{-4}$\\
 & $512$ & $-0.08072982$ & $3.52\times 10^{-5}$\\
 & $1024$ & $-0.08072982$ & $5.09\times 10^{-6}$\\
 & $2048$ & $-0.08072982$ & $<2\times 10^{-8}$\\
\addlinespace[7pt]
\multicolumn{4}{@{}l}{(b) 3D open SSEP, $L=4$ ($s=0.25413430$)}\\
\addlinespace[4pt]
GRU-VMC & $1\times 128$ & $-0.41327242$ & $0.5348(41)$\\
MPS (single-state) & $512$ & $-0.41287269$ & $5.74\times 10^{-1}$\\
\addlinespace[2pt]
\multirow{8}{*}{cpMPS} & $32$ & $-0.41177772$ & $3.26\times 10^{-1}$\\
 & $64$ & $-0.41162989$ & $1.26\times 10^{-1}$\\
 & $96$ & $-0.41161592$ & $7.49\times 10^{-2}$\\
 & $128$ & $-0.41161310$ & $5.91\times 10^{-2}$\\
 & $256$ & $-0.41160999$ & $2.84\times 10^{-2}$\\
 & $512$ & $-0.41160936$ & $1.28\times 10^{-2}$\\
 & $1024$ & $-0.41160926$ & $7.09\times 10^{-3}$\\
 & $2048$ & $-0.41160925$ & $6.21\times 10^{-3}$\\
\bottomrule
\end{tabular*}
\end{table}
\FloatBarrier

\subsection{Spectral gap extraction and finite-size scaling in the 2D open SSEP}\label{sec:S5.3}
Here we detail the extraction and finite-size scaling collapse of the 2D open SSEP spectral gap $\Delta(s,L)=\theta_0-\theta_1$ across $L=6,8,10,12,16,20$ presented in Fig.~4 of the Letter.

\begin{figure}[!htb]
\centering
\includegraphics[width=0.99\linewidth]{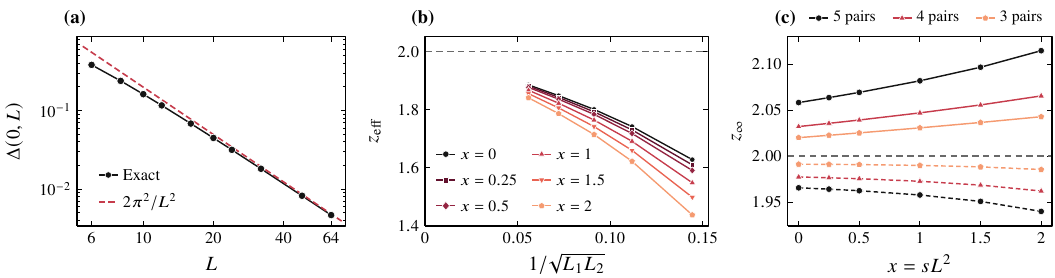}
\caption{Finite-size scaling of the 2D open SSEP gap. (a) Exact zero-bias gaps from the single-particle operator through $L=64$ and the asymptotic form $2\pi^2/L^2$ (dashed). (b) Local exponents for adjacent sizes among $L=6,8,10,12,16,20$. The black curve uses exact zero-bias gaps. Colored curves use direct cpMPS data at fixed $x=sL^2$. (c) Free intercepts at $u=0$ from linear (solid) and quadratic (dashed) fits using the largest five, four, or three size pairs. Horizontal gray lines mark $z=2$.}
\label{fig:ssep-gap-checks}
\end{figure}

\textit{Exact diffusive mode at zero bias.}
At $s=0$, the exact many-body spectral gap of the open SSEP equals the lowest eigenvalue of a single-particle diffusion operator~\cite{Salez2022}: $\Delta(0,L)=\lambda_{\min}(\mathcal{L}_{\rm grid}+B)$, where $\mathcal{L}_{\rm grid}$ is the positive lattice Laplacian and $B$ is a diagonal boundary matrix with unit entries on every boundary site (including corners, from injection and removal at rate $1/2$ each). Asymptotically, each spatial direction contributes $\pi^2/L^2$, giving $\Delta(0,L)\sim 2\pi^2/L^2$ [Fig.~\ref{fig:ssep-gap-checks}(a)]. At finite sizes, however, the effective diffusion length $\ell=\sqrt{2\pi^2/\Delta(0,L)}$ exceeds $L$ by boundary extrapolation ($1.22$ sites at $L=6$, $1.03$ at $L=20$, and $1.01$ at $L=64$), so a naive power-law fit over $L=6$--$20$ yields an apparent exponent of $1.78$ even for the exact $z=2$ zero-bias operator. Accounting for finite-size length shifts is therefore essential on accessible 2D lattices.

\textit{Drift of local exponents toward $z=2$ at fixed $sL^2$.}
Because the susceptibility peak shifts diffusively as $s_\chi\propto L^{-1.99}$ over $L=6$--$20$ (while $\chi_{\max}/N\propto L^{1.77}$), we compare lattices at fixed diffusive scaling variable $x=sL^2\in\{0.25,0.5,1,1.5,2\}$ (using six sweeps at $D=256$ for $L\le 12$, and eight sweeps at $D=192$ and $128$ for $L=16$ and $20$). Defining the two-point local exponent between adjacent sizes $(L_1,L_2)$ at geometric mean inverse size $u=(L_1L_2)^{-1/2}$,
\[
 z_{\rm eff}(L_1,L_2;x)=
 \frac{\ln[\Delta_x(L_1)/\Delta_x(L_2)]}{\ln(L_2/L_1)},
\]
we find that $z_{\rm eff}$ increases systematically with lattice size---rising from $1.63$ to $1.89$ at $x=0$ and from $1.44$ to $1.84$ at $x=2$ between $(6,8)$ and $(16,20)$ [Fig.~\ref{fig:ssep-gap-checks}(b)]. Extrapolating to $u\to 0$ via linear and quadratic fits brackets $z=2$ from opposite sides and converges steadily toward $z=2$ as the smallest size pairs are excluded [Fig.~\ref{fig:ssep-gap-checks}(c)].

\textit{Single-parameter gap collapse across the crossover.}
Combining the five fixed-$x$ points with the full crossover scans, we retain the 74 positive-bias points satisfying the strict resolution criterion $\Delta>\max(r_0,r_1)$ (certifying that the gap exceeds both full-space eigenstate residuals; open circles in the inset of Fig.~4 mark the first excluded point per size). Comparing linearly interpolated $\ln\Delta$ curves across overlapping lattice-pair intervals, unshifted $L^2\Delta$ scaling leaves a root-mean-square (rms) log discrepancy of $0.261$ (while a free power $L^{z_{\rm eff}}$ gives an effective finite-size exponent $z_{\rm eff}=1.64\pm 0.08$, reflecting the same boundary offset seen at $s=0$). To separate boundary length shifts in the gap amplitude and in the bias scale, we test
\begin{equation}
 \Delta(s,L)\simeq (L+a)^{-2}\mathcal{G}\!\left(s(L+b)^2\right),
 \label{eq:supp-fisher}
\end{equation}
whose leading $1/L$ correction to $L^2\Delta$ at fixed $x$ is $[2b\,x\mathcal{G}'(x)-2a\,\mathcal{G}(x)]/L$. For $0\le b\le 1.5$, both shifts are near unity at weak bias [$0<x\le 2$: $(a,b)=(1.34,1.23)$], whereas across the full scan the horizontal shift becomes negligible [$(a,b)=(2.24,0.04)$, changing the collapse rms from $0.1175$ to $0.1168$ ($0.6\%$)]. Setting $b=0$ keeps the unshifted diffusive horizontal axis $sL^2$ in Fig.~4 of the Letter and yields a single effective length shift $a=L_0=2.33$ (rms $0.128$), cleanly collapsing all $L=6$--$20$ data from the weak-bias diffusive plateau across the rapid gap closure.

\FloatBarrier
\section{Biorthogonal extension to the non-Hermitian open ASEP}\label{sec:S6}
Because the driven open ASEP violates detailed balance, its current-tilted generator $W_{\boldsymbol\lambda}^{\rm ASEP}$ in Eq.~\eqref{eq:asep-tilt} is non-Hermitian with distinct left and right leading eigenstates. Biorthogonal cpMPS optimizes independent left and right $m$-component MPS bases $\Phi_L=[\tilde\phi_1,\ldots,\tilde\phi_m]$ and $\Phi_R=[\phi_1,\ldots,\phi_m]$ and solves the projected generalized eigenproblem $(\Phi_L^\dagger W_{\boldsymbol\lambda}^{\rm ASEP}\Phi_R)\,\mathbf{c}_R = \theta_R(\Phi_L^\dagger \Phi_R)\,\mathbf{c}_R$. On 2D squares [$(p,q)=(0.9,0.1)$, $\lambda_y=-0.5$, grid step $\Delta\lambda_x=0.05$], subspaces are propagated along $\lambda_x$ with symmetry-partner augmentation at $D=96$ ($D=24$ in the smooth weak-bias tail of $L=50$), and $J_x,\chi_x$ follow from centered finite differences of $\theta_R/N$. On 3D cubes [$(p,q)=(0.99,0.01)$, $\lambda_y=\lambda_z=-1$, $D=96$, $\Delta\lambda_x=0.05$], scans use two-target shared truncation across the $0.45\le\lambda_x\le 0.65$ crossover ($L\ge 8$) and single-target truncation outside, evaluating $J_x,\chi_x$ on $\lambda_x\in[-0.50,0.95]$ from centered differences of the three-point moving average of $\theta_R/N$.

\begin{figure}[!htb]
\centering\includegraphics[scale=0.92]{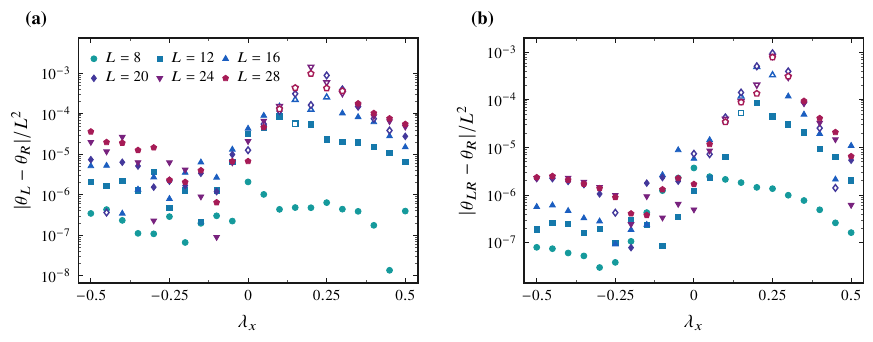}
\caption{Internal SCGF consistency for the 2D driven open ASEP ($\lambda_y=-0.5$, $L=8$--$28$, $\Delta\lambda_x=0.05$): (a) $|\theta_L-\theta_R|/L^2$ and (b) $|\theta_{LR}-\theta_R|/L^2$.}
\label{fig:asep-consistency}
\end{figure}

\begin{figure}[!htb]
\centering\includegraphics[scale=0.92]{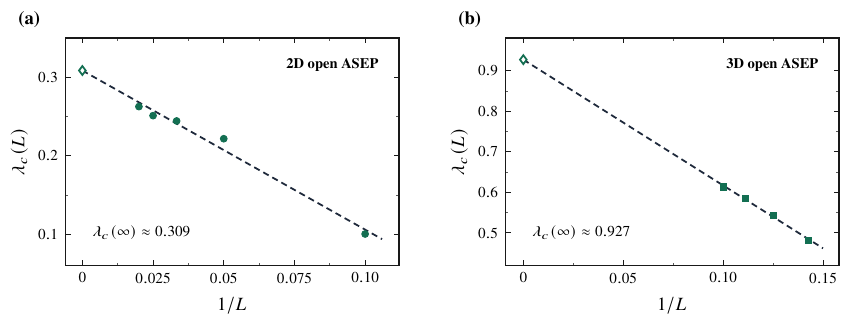}
\caption{Linear $1/L$ extrapolation of the three-point quadratic current-susceptibility peak $\lambda_c(L)$ from Figs.~2(e) and~2(f) of the Letter for (a) the 2D open ASEP ($L=10$--$50$, $\lambda_y=-0.5$) and (b) the 3D open ASEP ($L=7$--$10$, $\lambda_y=\lambda_z=-1$). Open diamonds at $1/L=0$ mark $\lambda_c(\infty)$.}
\label{fig:asep-extrapolation}
\end{figure}

Figure~\ref{fig:asep-consistency} certifies internal left--right consistency on 2D squares ($L=8$--$28$) by comparing the right-basis SCGF $\theta_R$, left-basis SCGF $\theta_L$, and biorthogonal Rayleigh quotient $\theta_{LR}=\ell^\dagger W_{\boldsymbol\lambda}^{\rm ASEP}r/(\ell^\dagger r)$: per-site discrepancies remain below $10^{-3}$ right across the sharpening crossover. From the full 2D ($L=10$--$50$) and 3D ($L=6$--$10$) scans in Figs.~2(e) and~2(f) of the Letter, three-point quadratic interpolation around the discrete maximum of $\chi_x/N$ locates the finite-size transition peaks $\lambda_c(L)$ in Table~\ref{tab:asep-peaks} (for $L=6$ in 3D, no interior peak develops below $\lambda_x=0.95$). Linear $1/L$ extrapolation (Fig.~\ref{fig:asep-extrapolation}) yields $\lambda_c(\infty)=0.3086$ ($R^2=0.9815$) in 2D, in quantitative agreement with 2D PEPS~\cite{HelmsChan2020}, and $\lambda_c(\infty)=0.9269$ ($R^2=0.9957$) over $L=7$--$10$ in 3D.

\begin{table}[!htb]
\centering
\caption{Quadratic-interpolated current-susceptibility peak positions $\lambda_c(L)$, peak heights $\chi_{x,\max}/N$, and linear $1/L$ extrapolations $\lambda_c(\infty)$ for the 2D ($L=10$--$50$) and 3D ($L=6$--$10$) driven open ASEP scans in Fig.~2 of the Letter.}\label{tab:asep-peaks}
\suppTableStyle
\begin{tabular}{ccccccccc}\toprule
\multicolumn{4}{c}{2D open ASEP ($\lambda_y=-0.5$)} && \multicolumn{4}{c}{3D open ASEP ($\lambda_y=\lambda_z=-1$)}\\
\cmidrule(r){1-4}\cmidrule(l){6-9}
$L$ & $1/L$ & $\lambda_c(L)$ & $\chi_{x,\max}/L^2$ && $L$ & $1/L$ & $\lambda_c(L)$ & $\chi_{x,\max}/L^3$\\\midrule
10 & 0.1000 & 0.1001 & 0.757 && 6 & 0.1667 & --- & ---\\
20 & 0.0500 & 0.2216 & 1.444 && 7 & 0.1429 & 0.4813 & 1.062\\
30 & 0.0333 & 0.2443 & 1.901 && 8 & 0.1250 & 0.5435 & 1.176\\
40 & 0.0250 & 0.2510 & 2.149 && 9 & 0.1111 & 0.5851 & 1.314\\
50 & 0.0200 & 0.2626 & 2.292 && 10 & 0.1000 & 0.6136 & 1.447\\\midrule
$\infty$ & 0 & $0.3086$ & ($R^2=0.9815$) && $\infty$ & 0 & $0.9269$ & ($R^2=0.9957$)\\\bottomrule
\end{tabular}
\end{table}

\FloatBarrier
\section{Square-lattice Ising transfer-matrix benchmark}\label{sec:S7}
Finally, to illustrate how the same coupled-subspace framework applies to equilibrium statistical mechanics, we benchmark cpMPS on the row-to-row transfer matrix of the zero-field 2D square-lattice Ising model on periodic cylinders of circumference $W$. Targeting the spin-flip $\mathbb{Z}_2$-even and $\mathbb{Z}_2$-odd leading transfer-matrix eigenstates simultaneously within a shared bond dimension $D=16$ (where $\mathbb{Z}_2$ symmetry renders the $2\times 2$ projected transfer matrix diagonal) directly yields the leading eigenvalue pair $(\lambda_0,\lambda_1)$ and the inverse longitudinal correlation length $\xi_W^{-1}=\log(\lambda_0/|\lambda_1|)$. As shown in Table~\ref{tab:ising}, finite-width critical couplings extracted from scale-invariant crossings of $W\xi_W^{-1}$ match exact strip transfer-matrix diagonalization to $6.8\times 10^{-7}$ for $W=(8,12)$ and $2.4\times 10^{-6}$ for $W=(12,16)$---cleanly resolving the physical finite-size drift toward Onsager's exact bulk critical point $K_c=\tfrac12\log(1+\sqrt{2})\approx 0.44068679$~\cite{Onsager1944}. Right at bulk $K_c$ on the $W=16$ cylinder, the dimensionless free energy per site converges from $0.93069636$ ($D=8$) to $0.93072002$ ($D=16$) against the exact strip value $0.93072038$, reducing variational truncation error to $3.6\times 10^{-7}$ (nearly four orders of magnitude smaller than the $1.0\times 10^{-3}$ finite-width shift from the infinite-plane value).

\begin{table}[!htb]\centering\caption{Finite-width critical couplings from crossings of $W\xi_W^{-1}$ on periodic 2D Ising strips ($D=16$ cpMPS versus exact strip transfer matrix).}\label{tab:ising}
\suppTableStyle
\begin{tabular}{cccc}\toprule Strip widths $W$ & cpMPS ($D=16$) & Exact strip & Absolute difference\\\midrule
8, 12 & 0.44031471 & 0.44031539 & $6.8\times 10^{-7}$\\
12, 16 & 0.44055857 & 0.44056100 & $2.4\times 10^{-6}$\\\bottomrule\end{tabular}
\end{table}

\FloatBarrier

\end{document}